\documentclass[11pt]{article}

\usepackage[letterpaper,margin=1in]{geometry}
\usepackage{newtxtext,newtxmath}
\usepackage{amsmath,mathtools,mathrsfs}
\usepackage{bm}
\usepackage{graphicx}
\usepackage[font=small,labelfont=bf]{caption}
\usepackage{tabularx}
\usepackage{booktabs}
\usepackage{multirow}
\usepackage{xcolor}
\usepackage{siunitx}
\usepackage{url}
\usepackage[numbers,sort&compress]{natbib}
\usepackage[title]{appendix}
\usepackage[colorlinks,allcolors=blue]{hyperref}
\usepackage[capitalize]{cleveref}

\graphicspath{{img/}}

\newcommand{\Le}{\mathit{Le}}
\newcommand{\Ze}{\mathit{Ze}}
\newcommand{\Pe}{\mathit{Pe}}
\newcommand{\huad}{\hat{u}_{\mathrm{ad}}}
\newcommand{\Tad}{T_{\mathrm{ad}}}

\newcommand{\Tu}{T_u}
\newcommand{\Lzk}{\Lambda_{\mathrm{ZK}}}
\newcommand{\Ld}{\Lambda_d}
\newcommand{\Lc}{\Lambda_{\mathrm c}}
\newcommand{\dd}{\,\mathrm{d}}
\newcommand{\trans}{\mathsf{T}}
\newcommand{\R}{\mathbb{R}}
\newcommand{\inner}[2]{\langle #1,#2\rangle}
\newcommand{\mat}[1]{\bm{#1}}
\newcommand{\vect}[1]{\bm{#1}}
\newcommand{\code}[1]{\texttt{#1}}
\DeclareMathOperator{\diag}{diag}

\title{Front-Attached Integral-Transform Solution of Premixed Flames Propagating in Adiabatic Planar Channels}
\author{Vinicius M. Sauer\thanks{Email: \href{mailto:vmsauer@csun.edu}{vmsauer@csun.edu}}\\[4pt]
\normalsize Department of Mechanical Engineering, California State University, Northridge,\\
\normalsize Northridge, CA 91330, USA}
\date{}

\begin{document}

\maketitle

\begin{abstract}
Premixed flames in channels with gaps comparable to the flame thickness curve under flow shear, with flame temperature and burning rate varying across the gap. Gap-averaged models remove this structure, whereas transverse expansions developed for plug flow do not readily extend to curved fronts. This work analyzes the steady, constant-density problem between adiabatic walls using a generalized integral transform in a front-attached coordinate system, where any single-valued flame sheet follows a coordinate line. At leading order, the reaction zone is represented by a flame sheet with a local Frank-Kamenetskii closure, with the ordering assumptions checked a posteriori. The outer fields are expanded in a fixed orthonormal basis of transverse diffusion eigenfunctions, representing shear and curvature through small coupling matrices. This reduces the analysis to a compact boundary-value problem for the modal amplitudes, front coefficients, and speed, solved in a fraction of a second per flame. The implementation is verified against closed-form solutions, conservation and energy balances, and refinement studies. Symmetric flame speeds agree with published finite-rate calculations within modeling uncertainty. Parameter sweeps decompose the burning rate into front area and arclength-averaged burning strength. For non-unit Lewis numbers, the change in burning strength is comparable to or greater than the increase in front area. Burning strength increases for Lewis numbers below unity and decreases above unity, along with the flame-temperature departure at the walls, where the front is convex toward the fresh gas, consistent with preferential diffusion.
\end{abstract}


\section{Introduction}
\label{sec:intro}
A premixed flame propagating through a channel forms a free boundary within a convection-diffusion field. Its position is unknown, and its shape is set by the velocity profile. The conditions across the flame front depend nonlinearly on the field it bounds. When the gap is comparable to the diffusive thickness of the front, none of these effects can be averaged away. Shear tilts the flame, and that tilt feeds back into transport through the metric of the curved interface. Moreover, the burning rate depends exponentially on temperature, which varies across the gap.

The problem is simplest for flames propagating freely between adiabatic walls. In this case, the governing problem is invariant under translation along the channel and reflection about its midplane, and the flame speed is an eigenvalue determined along with the front shape. However, reflection invariance does not imply symmetry. Non-symmetric flames arise in diffusive-thermal models at sufficiently low effective Lewis numbers and have also been observed in resolved calculations of lean hydrogen/air flames \citep{JimenezKurdyumov2017} and in experiments in Hele-Shaw gaps \citep{MejiaBoteroAlmarcha2026}. Mapping these phenomena across flow rate, channel width, and Lewis number requires many steady two-dimensional flame calculations, motivating an efficient solution method.

Constant-density analyses established the base configuration of flames in Poiseuille flow between adiabatic walls \citep{DaouMatalon2001} and with conductive heat losses \citep{DaouMatalon2002}, and identified Lewis-number effects in narrow open ducts \citep{KurdyumovFernandezTarrazo2002}. Using the same diffusive-thermal model, \citet{Kurdyumov2011} showed that symmetric flames between adiabatic walls with $\Le<1$ become unstable as the flow rate increases, whereas non-symmetric steady flames emerge and coexist with symmetric ones. Later studies examined thermal expansion \citep{ShortKessler2009,Dejoan2019}, which also influences the conditions for non-symmetric propagation. These studies solve a discretized two- or three-dimensional system for each flame, while stability analysis requires an additional eigenvalue problem for each steady state. Consequently, mapping flame speed and structure across parameter space remains laborious.

The present study examines whether the steady two-dimensional problem can be reduced, without averaging across the gap, to a small boundary-value problem in the longitudinal coordinate. Cross-sectionally averaged models assign one flame temperature to each cross-section \citep{JuXu2005} and therefore cannot capture a tilted front or transverse variations in flame temperature and burning rate. At the opposite extreme, \citet{PearceDaou2014} and \citet{DaouPearceAlMalki2018} showed that when the channel is thin relative to the flame thickness, the transverse structure can be replaced by longitudinal diffusivities enhanced through Taylor dispersion \citep{Taylor1953}. This reduction has since formed the basis of stability analyses of flames in shear flows \citep{DaouKellyLandel2023}. For gaps comparable to the reaction-zone thickness, \citet{RajamanickamDaou2023} derived a thick-reaction-zone model in which Taylor dispersion acts directly on the reaction zone. The non-symmetric flames cited above belong to a third regime, where the gap is comparable to the diffusive thickness but large relative to the reaction zone. The present formulation is developed for this regime: the transverse preheat structure is neither negligible nor determined by the mean, whereas the reaction zone remains thin.

A semi-analytical approach between averaged and resolved descriptions expands the two-dimensional outer problem into transverse modes. \citet{Veeraragavan2011} applied this approach to a planar combustor, obtaining flame speeds and the two-dimensional temperature field at a fraction of the cost of resolved calculations. Their solution assumes plug flow, and extending it to Poiseuille flow presents two difficulties. The first is geometric: under plug flow, a flat flame is an exact solution, so the jump conditions apply mode by mode at a single location. Under Poiseuille flow, by contrast, the flame is curved, and each mode is evaluated at a different longitudinal position along the front. As a result, the interface conditions form coupled nonlinear equations for the modal amplitudes and front shape, with no common interface position.

The other difficulty is spectral: the formulation must retain longitudinal diffusion at these scales. Separating $T=X(x)G(y)$ with $u=u(y)$ requires $X'/X$ to be constant. Setting $X=\exp{(rx)}$ yields,
\begin{equation}\label{eq:graetz}
    G''+\left[r^2-r\,u(y)\right]G=0
\end{equation}
which is a quadratic eigenproblem in $r$ (i.e., the extended Graetz problem, \citep{Deavours1974}). For a nonuniform velocity profile, the scalar eigenfunctions are generally not orthogonal in $L^2(0, 1)$. \citet{Papoutsakis1980} restored orthogonality by reformulating the problem as a self-adjoint system for temperature and axial flux on a doubled space, with eigenvectors that depend on the velocity profile. For a parabolic profile, the solutions to \cref{eq:graetz} are confluent hypergeometric functions, which lack the $L^2$ orthogonality required by the plug-flow coefficient expressions.

Integral-transform solutions are well established for convection-diffusion problems with axial conduction \citep{Cotta1990,CottaMikhailov1997}, as well as for irregular domains mapped onto regular ones, with geometry represented in the coupling coefficients \citep{Aparecido1989}. However, to the author's knowledge, no transverse-transform formulation combines a resolved diffusive-thermal preheat field, longitudinal diffusion, prescribed shear, and an unknown curved reaction sheet.

The present work develops a formulation that avoids both difficulties for freely propagating flames between adiabatic walls. The outer equations are written in the front-attached coordinate $s=x-F(\eta)$, where $x=F(\eta)$ is the flame sheet. In this coordinate, the interface conditions apply on the coordinate surface $s=0$ for any single-valued front, and all curvature effects enter through the metric terms in the transformed Laplacian. This mapping is a front-fixing transformation following \citet{Landau1950}. A classical eigenfunction integral transform \citep{MikhailovOzisik1984,Cotta1993} is then applied, using normalized cosines of the transverse diffusion operator for the species field, the front, and the temperature. The basis is orthonormal and flow-independent, whereas shear and curvature appear as coupling matrices outside the eigenproblem, as in the generalized integral transform technique. Consequently, there is no need to solve an eigenproblem such as \cref{eq:graetz}. The reaction zone is represented by a flame sheet, with the planar reaction strength evaluated at the local flame temperature. The result is a two-point boundary-value problem with $6M$ differential states and $M_F$ global parameters, where $M, M_F=O(10)$, solved by collocation and Newton iteration.

The method is computationally inexpensive enough to enable dense parameter sweeps on a single processor thread. The solution is compared with the finite-rate symmetric flames reported by \citet{Kurdyumov2011} and \citet{Kurdyumov2014}. The sheet-closure ordering assumptions are stated, and diagnostics for the computed flames are provided. The parameter sweeps are then used to decompose the burning rate of the symmetric flame into front area and mean burning strength. The study is limited to adiabatic walls, constant density, prescribed parallel flow, steady symmetric flames, and a leading-order thin-reaction-zone closure. The stability of the computed flames and non-symmetric solutions remains outside its scope.

The formulation and the solution method are presented in \cref{sec:formulation,sec:numerics}. The comparison with finite-rate calculations is provided in \cref{sec:validation}, followed by the Poiseuille base case in \cref{sec:results} and the discussion in \cref{sec:discussion}.

\section{Formulation}
\label{sec:formulation}
This section presents the model in the form used for solving it. The intermediate algebra (i.e., the metric expansion and the closed-form expression for the convection matrix) is provided in the appendices.

\subsection{Geometry, governing equations, and scaling}
\label{sec:governing}
\begin{figure}[t]
    \centering
    \includegraphics{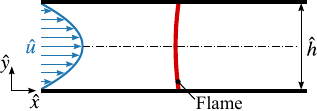}
    \caption{The physical system. Fresh mixture enters from the left with the prescribed Poiseuille profile $\hat u(\hat y)$, flowing between adiabatic, impermeable walls at $\hat y=0$ and $\hat y=\hat h$. Burned gas lies to the right of the flame. %
    The dash-dotted midplane represents the axis of reflection symmetry.}
    \label{fig:schematic}
\end{figure}

The model considers a premixed flame between two parallel plates separated by the channel height $\hat h$, as shown in \cref{fig:schematic}. The walls are adiabatic and impermeable; the model includes no solid-energy equation or wall heat-transfer model. The channel flow is prescribed and remains unaffected by heat release. The unburned mixture enters from the left with a prescribed longitudinal velocity, $\hat u(\hat y)$, and zero transverse velocity. Throughout this section, hats ($\hat{\phantom{a}}$) denote dimensional quantities. The model uses a diffusive-thermal formulation \citep{MatkowskySivashinsky1979}, with constant density $\hat\rho$, specific heat $\hat c_p$, conductivity $\hat k$, and diffusivity $\hat D$. It tracks a single normalized deficient-reactant mass fraction, $Y = \hat{Y}/\hat{Y}_u$, with $Y=1$ in the fresh gas ($\hat{Y}_u$) and $Y=Y_d$ in the burned gas. The main text assumes complete conversion, $Y_d=0$; an extension for a prescribed residual fraction is given in \cref{sec:leakage}. The thermal diffusivity is $\hat{\alpha} = \hat{k}/(\hat{\rho}\hat{c_p})$, and $\huad$ denotes the propagation speed of the planar adiabatic Frank-Kamenetskii flame, used as the reference solution throughout. All associated quantities carry the subscript `ad'. Using the longitudinal thermal length $\hat\ell=\hat\alpha/\huad$, we define the dimensionless variables as follows,
\begin{equation}\label{eq:groups}
    \begin{gathered}
        x=\frac{\hat x}{\hat\ell},\;\;
        \eta=\frac{\hat y}{\hat h},\;\;
        u=\frac{\hat u}{\huad},\;\;
        \varepsilon=\frac{\hat h}{\hat\ell},\;\;
        \Le=\frac{\hat\alpha}{\hat D}
    \end{gathered}
\end{equation}
Because $\partial_{\hat y}=\hat h^{-1}\partial_\eta$ and $\partial_{\hat x}=\hat\ell^{-1}\partial_x$, transverse diffusion is scaled by $\varepsilon^{-2}$ -- with $\varepsilon^2$ equal to the reduced Damköhler number $d$ used by \citet{Kurdyumov2011}. In a frame moving at speed $c$, the relative velocity is $q(\eta) = u(\eta)-c$. The governing equations for the dimensionless temperature, $T = \hat{T}/\hat{T}_\mathrm{ad}^\circ$, where $\hat{T}_\mathrm{ad}^\circ$ is the adiabatic flame temperature of a reference mixture, and the normalized species mass fraction are given by
\begin{subequations}
    \begin{gather}
        q(\eta)\partial_x Y
        = \Le^{-1}\left(
            \partial_x^2 Y
            + \varepsilon^{-2} \partial_\eta^2 Y
        \right)
        - \omega
        \label{eq:species}
        \\
        q(\eta)\partial_x T
        = \partial_x^2 T
        + \varepsilon^{-2} \partial_\eta^2 T
        + \gamma \omega
        \label{eq:energy_full}
    \end{gather}
\end{subequations}
where $\Le = \hat{\alpha}/\hat{D}$ is the Lewis number, and $\gamma = \Tad - T_u = \hat q_c\hat Y_u/(\hat c_p\hat T_\mathrm{ad}^\circ)$ is the dimensionless heat release. Here, $\hat q_c$ denotes the heat released per unit mass of the deficient reactant, $T_u=\hat T_u/\hat T_\mathrm{ad}^\circ$ is the fresh-gas temperature, and $\Tad=\hat T_\mathrm{ad}/\hat T_\mathrm{ad}^\circ$ is the dimensionless adiabatic flame temperature. In this definition, $\hat T_\mathrm{ad}$ is the adiabatic flame temperature of the mixture under consideration; all calculations in the main text use the reference mixture, for which $\Tad=1$. The reaction is modeled as a single, irreversible step that is first order in the deficient reactant, $\hat\omega = \hat{\rho} \hat{Y} \hat{B} \exp(-\hat{E}_a/ \hat{R} \hat{T})$, where $\hat{B}$ is the pre-exponential factor, $\hat{E}_a$ is the activation energy, and $\hat{R}$ is the universal gas constant. The dimensionless reaction rate is $\omega=\hat\omega\hat\ell/(\hat\rho\hat Y_u\huad)$, and Fickian diffusion with a constant Lewis number is assumed. Soret and Dufour effects, multicomponent diffusion, radiation, viscous dissipation, pressure work, and body-force work are neglected. Outside the reaction zone, the equations reduce to
\begin{subequations}
    \begin{align}
        q(\eta)\partial_x Y&
        =\Le^{-1}\left(
            \partial_x^2 Y
            + \varepsilon^{-2} \partial_\eta^2 Y
        \right)
        \label{eq:outer_species}
        \\
        q(\eta)\partial_x T&
        = \partial_x^2 T
        + \varepsilon^{-2} \partial_\eta^2 T
        \label{eq:outer_temp}
    \end{align}
\end{subequations}
where \cref{eq:outer_species} holds upstream of the sheet and \cref{eq:outer_temp} holds both upstream and downstream. The uniform post-flame value $Y^+=Y_d$ is an exact downstream solution. Here, `$-$' and `$+$' denote the upstream and downstream limits at the flame sheet, respectively. It satisfies the downstream species equation and both Neumann wall conditions identically, eliminating the need to solve the downstream species equation. A Poiseuille velocity profile is prescribed as
\begin{equation}\label{eq:poiseuille}
    u(\eta) = 6 U \eta(1-\eta),
    \qquad
    \int_0^1{u d\eta} = U
\end{equation}
where $U$ is the dimensionless mean velocity, scaled by the planar flame speed and referred to below as the flow rate, consistent with the reference work. The model also supports the mean-preserving family $u_\sigma(\eta) = U \left[ 1 + \sigma\left( 6 \eta(1 - \eta) - 1 \right) \right]$, which spans plug flow ($\sigma = 0$) to \cref{eq:poiseuille} ($\sigma = 1$) at a fixed flow rate. Results are reported for plug flow ($\sigma=0$) in the planar verification and for full Poiseuille flow ($\sigma=1$) otherwise. The walls are impermeable to species and adiabatic, i.e.,
\begin{equation}\label{eq:wall_bc}
    \begin{gathered}
        \partial_\eta Y(x,0) = \partial_\eta Y(x,1) = 0\\
        \partial_\eta T(x,0) = \partial_\eta T(x,1) = 0
    \end{gathered}
\end{equation}

Because neither these conditions nor the velocity and outer equations depend on $x$, the problem is translationally invariant along the channel. Shifting a solution $(Y,T,F)$ by any constant therefore gives another solution, so its position is undetermined. A steady flame can exist only in the frame moving with it, and the frame speed $c$ is an eigenvalue determined along with the front shape. The propagation speed relative to the wall is $u_F=-c$.

\begin{figure}[!t]
    \centering
    \includegraphics{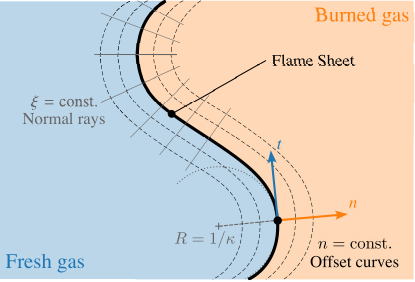}
    \caption{Flame-attached coordinates near the sheet. The signed normal distance $n$ remains constant along offset curves, whereas the arclength $\xi$ remains constant along normal rays. The unit normal $\vect n$ points from fresh gas to burned gas, and $\vect t$ is the unit tangent. $R=1/|\kappa|$ is the local radius of curvature, and $\kappa>0$ where the sheet is convex toward the burned gas.}
    \label{fig:front}
\end{figure}

\subsection{Flame-sheet limit and local reaction closure}
\label{sec:sheet}
The large-activation-energy parameter is denoted by $\delta=\Ze^{-1}$, with the Zel'dovich number defined as $\Ze = \hat{E}_a(\hat{T}_\mathrm{ad}-\hat{T}_u)/(\hat{R} \hat{T}_\mathrm{ad}^2)$. The reaction-zone thickness scales as $\hat\delta_R=O(\hat\ell\delta)$. The constant-property equations are written in intrinsic coordinates $(n,\xi)$ near the sheet, as shown in \cref{fig:front}. Here, $n$ is the signed normal distance and $\xi$ the arclength, both scaled by $\hat\ell$. Introducing the coordinate $N=n/\delta$ and the standard Zel'dovich-Kamenetskii (ZK) amplitudes \citep{Williams1985,BuckmasterLudford1982,Buckmaster1993,Law2006},
\begin{subequations}
    \begin{gather}
        T(N, \xi)
        = T_F(\xi)
        + \delta \Theta_0(N, \xi)
        + \delta^2 \Theta_1(N, \xi)
        + \cdots\\
        Y(N, \xi)
        = \delta \mathcal{Y}_0(N, \xi)
        + \delta^2 \mathcal{Y}_1(N, \xi)
        + \cdots\\
        \omega = \delta^{-1} \Omega_0 + \Omega_1 + \cdots
    \end{gather}
\end{subequations}
The leading inner balance is given by
\begin{equation}\label{eq:inner}
    \Le^{-1} \partial_N^2 \mathcal{Y}_0 - \Omega_0 = 0,
    \qquad
    \partial_N^2 \Theta_0 + \gamma \Omega_0 = 0
\end{equation}
This balance depends on the ordering of the outer solution near the sheet. On the scale $\hat\ell$, the front slope $\partial_\eta F/\varepsilon$, the curvature, and the tangential derivatives of the outer fields are all $O(1)$. The normal component of the relative velocity, $q\,n_x = q/J$, is also $O(1)$, whereas $\Le=O(1)$ remains fixed as $\Ze\to\infty$. We assume the flame temperature satisfies $T_F - \Tad = O(\Ze^{-1})$, so the rate exponent remains $O(1)$. With these assumptions, normal convection, the curvature term in the intrinsic Laplacian, and convection and diffusion along $\xi$ are smaller by $O(\Ze^{-1})$ and therefore do not appear in \cref{eq:inner}. Because the species diffusivity is $\Le^{-1}$, normal convection carries the factor $\max(1,\Le)\,|q\,n_x|$. Consequently, a large normal velocity or Lewis number weakens the separation.

Adding the two equations in \cref{eq:inner}, multiplying the species equation by $\gamma$, and integrating twice yields the first integral,
\begin{equation}\label{eq:first_integral}
    \Theta_0+\frac{\gamma}{\Le}\mathcal Y_0=a(\xi)\,N+b(\xi)
\end{equation}
On the burned side, $\mathcal Y_0\to0$ for complete conversion, and the outer temperature near the sheet is $T^+ = T_F+\delta N\, \partial_n T^+ +\cdots$. Matching gives $a=\partial_n T^+|_F$, the burned-side normal temperature gradient of the outer solution, and $b=0$, where $T_F$ is the sheet temperature. If $\partial_n T^+ = O(1)$, the inner temperature rises linearly into the burned gas, so the rate depends on both the burned-side slope and $\mathcal Y_0$. Consequently, the standard closure requires $\partial_n T^+ = O(\Ze^{-1})$, as assumed in the higher-order jump conditions of \citet{Dold2003}. At the next order, these conditions include the burned-side gradient, curvature, and flow, along with the departure $T_F - \Tad$. With $a=0$ at leading order, $\Theta_0 = -(\gamma/\Le) \mathcal Y_0$, and the species equation reduces to an autonomous equation for $\mathcal Y_0$. Multiplying it by $\partial_N \mathcal Y_0$ and integrating across the layer gives the reaction strength as a function of $T_F$ alone. For $\Le-1=O(1)$, the departure $T_F - \Tad$ is not generally small for a curved and sheared front. Therefore, this condition and the burned-side slope are checked a posteriori at the largest flow rate in each computed family (\cref{sec:discussion}).

At each slow location, the inner problem is locally planar, with the two-dimensional outer solution entering only through the parameter $T_F$. Thus, to leading order, the planar jump conditions hold pointwise along the curved sheet. This local reduction also requires the reaction zone to be thin relative to every length scale over which the outer solution varies along the sheet: the channel height, the local radius of curvature, and the tangential variation scale of the flame temperature,
\begin{equation}\label{eq:sheet_validity}
    \begin{gathered}
        \frac{\hat\delta_R}{\hat h}=O\!\left(\frac{1}{\Ze\,\varepsilon}\right)\ll1,
        \qquad
        \hat\delta_R|\hat\kappa|=O\!\left(\frac{|\kappa|}{\Ze}\right)\ll1,\\
        \frac{\hat\delta_R}{\hat T_F}\left|\frac{\partial\hat T_F}{\partial\hat\xi}\right|
        =O\!\left(\frac{1}{\Ze\,T_F}\left|\frac{\partial T_F}{\partial\xi}\right|\right)\ll1
    \end{gathered}
\end{equation}
where the dimensionless curvature is defined as $\kappa=\hat\ell\hat\kappa=-\partial_\eta^2F/(\varepsilon^2J^3)$ and is positive when the sheet is convex toward the burned gas ($J$ is defined in \cref{eq:metric}). The arclength $\xi$ is scaled by $\hat\ell$. The ordering above also imposes a condition on the flow and a matching condition, given by
\begin{equation}\label{eq:sheet_order}
    \frac{\max(1,\Le)\,|q\,n_x|}{\Ze}\ll1,
    \qquad
    \frac{|\partial_nT^+|}{|\partial_nT^-|}=O\!\left(\frac{1}{\Ze}\right)
\end{equation}
The second ratio compares the normal temperature gradients on the burned and unburned sides of the sheet. For a planar adiabatic flame, it vanishes, and the convection ratio is $\max(1,\Le)/\Ze$. The first condition in \cref{eq:sheet_validity}, $\Ze\,\varepsilon \gg 1$, depends only on the parameters. The remaining conditions depend on the computed front, and their values are reported in \cref{sec:discussion}. These ratios quantify the magnitudes of the terms omitted from \cref{eq:inner}. However, since order symbols do not specify coefficients, the ratios serve as warnings of modeling uncertainty rather than error bounds. \citet{Kurdyumov2019} examines the accuracy of the flame-sheet description for flames in narrow channels with heat losses.

With $\vect n$ pointing from fresh to burned gas and $[\,\cdot\,]^+_-=(\cdot)^+-(\cdot)^-$ denoting the jump across the sheet, the temperature remains continuous. The post-flame species condition requires $Y^-=Y^+=Y_d$ on the sheet, with $Y_d=0$ for complete conversion. The reaction strength $\Lambda>0$ is defined by
\begin{equation}
    -\frac{1}{\Le} \left.
        \frac{\partial Y^-}{\partial n}
    \right|_F = \Lambda,
    \qquad
    \left[
        \frac{\partial T}{\partial n}
    \right]^+_- + \gamma\Lambda = 0
    \label{eq:jumps}
\end{equation}
For one-step Arrhenius kinetics, the first integral and solvability condition for \cref{eq:inner} yield the ZK reaction strength \citep{Zeldovich1985}. Because $\xi$ appears in the leading-order inner problem only as a parameter, the planar result holds locally, with the resolved outer flame temperature replacing the planar temperature~\citep{Schoegl2019}, yielding
\begin{equation}
    \Lzk(T_F)
    =\left(\frac{T_F}{\Tad}\right)^{2}
    \exp\left[\frac{\Ze\,\Tad}{2\gamma}\left(1-\frac{\Tad}{T_F}\right)\right]
    \label{eq:zk}
\end{equation}

At $O(\delta^0)$, curvature, normal and tangential convection, diffusion, finite-activation-energy rate corrections, and matching data from the resolved preheat zone govern the linearized inner operator. Its solvability condition therefore gives an $O(\Ze^{-1})$ correction that is not a universal function of curvature alone. The hydrodynamic flame-front theory \citep{MatalonMatkowsky1982,Clavin1985}, as formulated by \citet{Matalon2003}, uses a Markstein description that accounts for density changes and variable transport. The present model uses the same leading-order separation but prescribes a constant-density velocity and explicitly resolves the two-dimensional preheat zone. A Markstein term from that theory should therefore not be added to \cref{eq:zk}: its reference surface and coefficient are incompatible with the present model, and the transport resolved here would be counted twice.

\subsection{Front-attached coordinates}
\label{sec:front}
The sheet is described by $x = F(\eta)$, where $0 \leqslant \eta \leqslant 1$. Since $x$ and the dimensional transverse coordinate are measured on different length scales, the physical slope is $\partial_\eta F / \varepsilon$, and the metric factor is
\begin{equation}\label{eq:metric}
    \begin{gathered}
        J(\eta)
        = \sqrt{
            1
            + \left(
                \frac{\partial_\eta F}{\varepsilon}
            \right)^{2}
        },\\
        \vect n = \frac{(1,\,-\partial_\eta F / \varepsilon)}{J},
        \qquad
        \vect t=\frac{(\partial_\eta F / \varepsilon,\,1)}{J}
    \end{gathered}
\end{equation}
The front-attached coordinate $s=x-F(\eta)$ places the sheet at $s = 0$, with $s < 0$ upstream. By the chain rule, $\partial_x|_\eta = \partial_s|_\eta$ and $\partial_\eta|_x = \partial_\eta|_s - \partial_\eta F\,\partial_s$. Applying the second operator twice yields the exact transformed anisotropic Laplacian,
\begin{equation}
    \nabla_\varepsilon^2 Z
    = J^2 \partial_s^2 Z
    - \frac{2 \partial_\eta F}{\varepsilon^2} \partial_s\partial_\eta Z
    + \frac{1}{\varepsilon^2} \partial_\eta^2 Z
    - \frac{\partial_\eta^2 F}{\varepsilon^2} \partial_s Z
    \label{eq:transformed_laplacian}
\end{equation}
for a scalar $Z$. With this operator, the outer equations become $q(\eta) \partial_s Z = \mathcal D \nabla_\varepsilon^2 Z$, where the diffusion coefficients are $\mathcal D = \Le^{-1}$ for species and $\mathcal D=1$ for temperature. The intermediate steps are given in \cref{app:transform}. For a flat front, $\partial_\eta F = \partial_\eta^2 F = 0$ and $J = 1$, so \cref{eq:transformed_laplacian} reduces to the straight-coordinate operator. This flat-front limit provides a regression test for the matrices.

\subsection{Transverse eigenfunction transforms}
\label{sec:transforms}
For an orthonormal basis $\{\psi_n\}_{n\geqslant0}$ on the interval $0\leqslant\eta\leqslant1$, the transform pair is defined as
\begin{equation}
    \begin{gathered}
        \overline Z_n(s)=\int_0^1\psi_n(\eta)Z(s,\eta)\dd\eta,\\
        Z(s,\eta)=\sum_{n=0}^{\infty}\overline Z_n(s)\psi_n(\eta)
    \end{gathered}
    \label{eq:transform_pair}
\end{equation}
The pair defines a classical eigenfunction integral transform over a finite interval \citep{MikhailovOzisik1984,Ozisik1993,Cotta1993,CottaMikhailov1993}. Its basis is derived solely from the transverse diffusion operator, leaving the convective term out of the eigenproblem. Therefore, no eigenproblem of the form given in \cref{eq:graetz} arises.

Because the walls are impermeable and adiabatic, the species and temperature fields satisfy homogeneous Neumann conditions and can therefore be expanded in the same basis. The solution to $-\psi_n''=k_n^2\psi_n$ subject to $\psi_n'(0)=\psi_n'(1)=0$ consists of cosine functions,
\begin{equation}
    \begin{gathered}
        k_n=n\pi\ \ (n=0,1,\ldots),\qquad
        \psi_0=1,\\
        \psi_n=\sqrt2\cos(n\pi\eta)\ \ (n\geqslant1)
    \end{gathered}
    \label{eq:species_basis}
\end{equation}
which form an orthonormal set and satisfy $\psi_n(1-\eta)=(-1)^n\psi_n(\eta)$.

Since every mode satisfies the wall condition, the expansion satisfies it identically at every modal truncation. The basis diagonalizes direct transverse diffusion, $\inner{\psi_i'}{\psi_j'}=k_j^2\delta_{ij}$, but not the full problem. Under Poiseuille flow, $\int_0^1 q\psi_i\psi_j\dd\eta$ is nonzero for $i\ne j$, whereas the curved-front factors $J^2$, $\partial_\eta F$, and $\partial_\eta^2 F$ add further coupling between modes. This coupling is the trade-off for retaining an orthonormal basis: it yields small, dense matrices instead of a non-self-adjoint eigenproblem.

Far from the sheet, the temperature is uniform across the channel and approaches the upstream and downstream limits, $T_{\mathrm{left}}=T^-(-\infty,\eta)$ and $T_{\mathrm{right}}=T^+(+\infty,\eta)$. A uniform field has only a $\psi_0$ coefficient. The computational domain is truncated to $-L\leqslant s\leqslant L$, where $L>0$ is the half-length; the upstream and downstream intervals are $[-L,0]$ and $[0,L]$, respectively. Thus, the far-field conditions are $\vect a^-(-L)=T_{\mathrm{left}}\vect e_0\equiv\vect a_{-\infty}$ and $\vect a^+(L)=T_{\mathrm{right}}\vect e_0\equiv\vect a_{+\infty}$. On the infinite domain, the two far-field temperatures are not independent. Integrating the species and energy equations across the channel and assuming that the gradients decay far from the sheet yields
\begin{equation}\label{eq:farfield_link}
    T_{\mathrm{right}}=T_{\mathrm{left}}+\gamma\left(1-Y_d\right)
\end{equation}
which becomes $T_{\mathrm{left}}+\gamma$ under complete conversion. The upstream value $T_{\mathrm{left}}$ is prescribed, and $T_{\mathrm{right}}$ is calculated from \cref{eq:farfield_link} using the current value of $\gamma$, ensuring that the far-field data remain consistent as $\gamma$ varies. On the truncated domain, prescribing these values at $s=\pm L$ does not impose zero diffusive flux. The resulting fluxes at $s=\pm L$ are small but nonzero, contributing to the domain error evaluated in \cref{sec:solver}.

The front itself is expanded using the normalized Neumann basis for the scalar field,
\begin{equation}\label{eq:front_expansion}
        F(\eta)=\sum_{m=0}^{M_F-1}f_m\psi_m(\eta)
\end{equation}
with $\partial_\eta F(0)=\partial_\eta F(1)=0$. This ensures that the flame meets both walls orthogonally, as required by the impermeable walls and the uniform sheet value. Differentiating $Y^-(F(\eta),\eta)=Y_d$ along the sheet gives $\partial_xY\,\partial_\eta F+\partial_\eta Y=0$. At each wall, $\partial_\eta Y=0$. Since the upstream species gradient at the sheet is nonzero, i.e., $\partial_xY\neq0$, it follows that $\partial_\eta F=0$. This argument assumes that the sheet and the upstream species field are continuously differentiable up to the wall, and that the thin wall layer where the reaction zone meets the wall is unresolved. Since $\psi_0=1$ is the only mode with a nonzero mean, $f_0$ represents the channel-mean front position. Even- and odd-indexed modes are symmetric and antisymmetric about the midplane, respectively. Consequently, a front symmetric about the midplane contains only even-indexed modes.

\subsection{The transformed system}
\label{sec:modal}
The forward transform operator $\mathsf T_i\{\cdot\}=\int_0^1\psi_i(\cdot)\dd\eta$ is applied to $q(\eta)\partial_s Z=\mathcal D\nabla_\varepsilon^2Z$ using the exact inverse \cref{eq:transform_pair}, differentiating term by term. For $i,j \geqslant 0$,
\begin{equation}\label{eq:matrices}
    \begin{gathered}
        A_{ij} = \int_0^1J^2\psi_i\psi_j\dd\eta, \quad
        B_{ij} = \int_0^1\psi_i\frac{\partial_\eta F}{\varepsilon^2}\psi_j'\dd\eta,\\
        C_{ij} = \int_0^1\psi_i\frac{\partial_\eta^2 F}{\varepsilon^2}\psi_j\dd\eta, \quad
        K_{ij} = \int_0^1\frac{\psi_i'\psi_j'}{\varepsilon^2}\dd\eta, \\
        Q_{ij} = \int_0^1q(\eta)\psi_i\psi_j\dd\eta
    \end{gathered}
\end{equation}
The boundary term arising from integrating the direct transverse diffusion term by parts vanishes. Collecting the terms yields, for every $i \geqslant 0$,
\begin{equation}\label{eq:exact_infinite}
	\sum_{j=0}^{\infty}\Bigg\{A_{ij}z_j''
    -\Bigg[\frac{Q_{ij}}{\mathcal D} + 2B_{ij}+C_{ij}\Bigg]z_j'
    -K_{ij}z_j\Bigg\}=0
\end{equation}
This is the exact transverse-transform representation of the outer partial differential equation; the mode count $M$ is selected only at this stage. Retaining the principal $M\times M$ blocks discards the coupling sums for $j\geqslant M$, yielding
\begin{equation}
	\mat A\vect z''
	-\left[\frac{\mat Q}{\mathcal D} + 2\mat B+\mat C\right]\vect z'
	-\mat K\vect z=\vect 0
	\label{eq:modal_truncated}
\end{equation}
which is the only transverse spectral approximation for the outer transport problem. The matrix $\mat K=\diag[(k_n/\varepsilon)^2]$ is diagonal. The matrices are the same in the species and temperature equations, which differ only through $\mathcal D$. Since $J^2>0$, $\mat A$ is symmetric positive definite, so \cref{eq:modal_truncated} can be solved for $\vect z''$. The upstream species system, with $\mathcal D=\Le^{-1}$, is then given by
\begin{equation}
		\mat A\vect y''
		-\left[\Le\,\mat Q+2\mat B+\mat C\right]\vect y'
		-\mat K\vect y=\vect0
	\label{eq:species_modal}
\end{equation}
on $-L<s<0$, and the two temperature branches satisfy, with $\mathcal D=1$,
\begin{equation}
	\mat A\vect a^{\pm\prime\prime}
	-\left[\mat Q+2\mat B+\mat C\right]\vect a^{\pm\prime}
	-\mat K\vect a^{\pm}=\vect 0
	\label{eq:temperature_modal}
\end{equation}
The matrices depend on the global front coefficients via $J$, $\partial_\eta F$, and $\partial_\eta^2 F$, and on $c$ through $\mat Q$, but are independent of $s$. Since the wall conditions are homogeneous, the transformed equations contain no forcing terms; all nonlinearity is therefore confined to the front and interface conditions. For a flat front, orthonormality yields $\mat A=\mat I$ and $\mat B=\mat C=\vect 0$, recovering the conventional straight-coordinate transform system.

\subsection{Interface conditions and the free boundary}
\label{sec:interface}
In the attached coordinates, the tangential derivative of a field continuous across the sheet is also continuous. Thus, the jump in its normal derivative depends only on $\partial_s$ and the metric factor $J$ (see \cref{app:interface}). Because the sheet condition imposes $Y^-(0,\eta)=Y_d$ uniformly along the front, its tangential derivative vanishes ($\partial_nY^-=J\partial_s Y^-$), so the diffusive consumption rate is given by
\begin{equation}
		\Ld(\eta)=-\frac{J}{\Le}\,\partial_s Y^-(0,\eta)
		=-\frac{J}{\Le}\sum_{j}y_j'(0)\psi_j(\eta)
	\label{eq:lambda_d}
\end{equation}
Writing $T=\sum_ja_j\psi_j$ on both sides, the temperature continuity at $s=0$ becomes $\vect a^+(0)-\vect a^-(0)=\vect0$. The flame temperature supplied to the chemistry is then reconstructed pointwise as
\begin{equation}
	T_F(\eta)=\sum_{j}a_j^-(0)\psi_j(\eta)
	\label{eq:flame_temperature}
\end{equation}
Additionally, defining $N_{ij}=\int_0^1\psi_iJ\psi_j\dd\eta$ and $\lambda_i=\int_0^1\psi_i\Lc(T_F)\dd\eta$, where $\Lc=\Lzk$ denotes the closure strength for complete conversion, the heat-flux jump is given by
\begin{equation}
	\mat N\left[\vect a^{+\prime}(0)-\vect a^{-\prime}(0)\right] +\gamma\vect\lambda=\vect0
	\label{eq:temp_jump_modal}
\end{equation}
The free boundary is determined by requiring diffusive consumption to match the local closure. At finite resolution, this condition is imposed on the first $M_F$ transform moments, using the test functions $\chi_k=\psi_k$, i.e.,
\begin{equation}
	R_k^{\mathrm{chem}}
	=\int_0^1\chi_k(\eta)\left\{\Ld(\eta)-\Lc\!\left[T_F(\eta)\right]\right\}
	\dd\eta=0
	\label{eq:chemistry_moments}
\end{equation}
with $k=0,\dots,M_F-1$. At convergence, the retained moments vanish, but the pointwise residual may remain. This residual is reported as a truncation diagnostic, not treated as an additional boundary condition.

\subsection{The finite boundary-value problem}
\label{sec:bvp}
The upstream and downstream branches are mapped onto a common computational interval. The modal amplitudes of \cref{eq:species_modal} and \cref{eq:temperature_modal}, together with their longitudinal derivatives, form a first-order system with $6M$ differential states. The $6M$ gas-field conditions consist of the far-field values at $s=\pm L$ from \cref{sec:transforms}, the uniform sheet value of the species, temperature continuity, and the heat-flux jump \cref{eq:temp_jump_modal}. The $M_F$ chemistry moments in \cref{eq:chemistry_moments} provide the free-boundary residuals. The first-order system, gas-field conditions, and dimension count are presented in \cref{app:bvp}. Since $\partial_\eta\psi_0=0$, the mean front coefficient $f_0$ appears in neither the matrices nor the flame temperature. Translation invariance therefore gives a neutral mode in the $f_0$ direction, which is removed by fixing the phase, $f_0=F_{\mathrm{phase}}$, where $F_{\mathrm{phase}}$ is an arbitrary fixed value for the mean front position and is set to zero in every calculation. Because the phase is a normalization rather than a physical parameter, the speed replaces $f_0$ among the unknown global parameters,
\begin{equation}
	\vect P=(f_1,\dots,f_{M_F-1},c)^\trans
	\label{eq:parameters}
\end{equation}
and the $k=0$ moment, i.e., the zero transverse moment $\int_0^1(\Ld-\Lc)\dd\eta=0$, is included as a residual alongside $c$. This zero moment has unit weight, whereas the physical integrated burning rate uses the arclength weight $J$ (\cref{eq:burning_identity}). The speed is determined by the coupled system as a whole: the $6M+M_F$ residuals for the $6M$ states and $M_F$ unknown parameters are solved simultaneously as one nonlinear problem.

\section{Solution method}
\label{sec:numerics}
\subsection{Boundary-value problem}
\label{sec:solver}
All coefficient integrals in \cref{eq:matrices} are one-dimensional and use $N_q$ Gauss-Legendre nodes on $[0,1]$. The nodes are symmetric about the midplane to round-off, as required by the parity checks in \cref{sec:parity}. The node count $N_q$ is substantially larger than the number of retained modes, so the quadrature does not act as a transverse mesh. For each trial parameter vector, the matrices and the fields $T_F$, $\partial_s Y^-$, and $\Lc$ are evaluated at the quadrature nodes on the current front.

Because the velocity in \cref{eq:poiseuille} is a constant plus a multiple of $\eta(1-\eta)$, the convection matrix can be computed analytically. Writing $q=q_0+q_2\eta(1-\eta)$,
\begin{equation}
	\begin{gathered}
		Q_{mn}=q_0\delta_{mn}+q_2I_{mn},\\
		I_{mn}=\int_0^1\eta(1-\eta)\psi_m\psi_n\dd\eta
	\end{gathered}
	\label{eq:Q_analytic}
\end{equation}
with $I_{mn}$ given in closed form in \cref{app:qmatrix}. The coefficient $I_{mn}$ vanishes whenever $m+n$ is odd, and agreement with quadrature provides a regression test.

The two-point problem is solved with the collocation method of \citet{Kierzenka2001}, using adaptive mesh refinement in $\tau$ as implemented in \code{scipy.integrate.solve\_bvp} (SciPy~1.18). Analytic Jacobians with respect to the state and unknown parameters are supplied to the solver, and the tolerances are reported with each result. Each calculation begins at full shear, $\sigma=1$, from the planar flame at $U=0$, an exact solution. The flow rate $U$ (or another control parameter) is then varied from this state, using each converged solution as the initial guess for the next, to continue the symmetric flames. Alternatively, $\sigma$ can be varied from plug flow, but this was not needed for the calculations reported here. During non-physical Newton iterates, a small positive temperature floor and a clip on the exponential argument in \cref{eq:zk} may be applied, although neither safeguard is needed for any reported solution.

The mode counts $M$ and $M_F$ denote the channel indices $0,\dots,M-1$ and $0,\dots,M_F-1$ in \cref{eq:species_basis,eq:front_expansion}. Symmetric flames retain only even indices (\cref{sec:parity}). For example, choosing $M=M_F=10$ retains the indices $\{0,2,4,6,8\}$, yielding $30$ differential states and five unknown parameters: $f_2,f_4,f_6,f_8$, and $c$. On a single thread of an Apple M5 Pro processor, solving for a converged neighbor takes a fraction of a second, while a complete sweep over flow rate takes a few seconds. Since no comparison at matched accuracy has been made against a discretization of the full two-dimensional problem, no relative speed-up is claimed.

A small boundary residual indicates only that the truncated equations have been solved accurately. Truncation error is assessed by varying $M$, $M_F$, $N_q$, $L$, and the tolerance separately for the most strongly curved states in \cref{sec:results}. Starting from $M=M_F=10$, $N_q=64$, $L=16$, and a tolerance of $10^{-6}$, the speed changes by less than $10^{-3}$ when the mode counts are increased to $M=M_F=18$ or the domain is extended to $L=32$. Changes due to quadrature and tolerance are negligible. The pointwise closure residual is largest at the wall and decreases as $M$ increases, as does the energy-balance residual in \cref{eq:energy_balance}. Wall curvature converges more slowly than speed, changing by a few percent under the same refinement. Nevertheless, these errors are much smaller than the effects reported in \cref{sec:results}.

\subsection{Reflection symmetry and the even subspace}
\label{sec:parity}
Let $\mathcal S$ denote reflection about the midplane, defined by $(\mathcal SZ)(s,\eta)=Z(s,1-\eta)$ and $(\mathcal SF)(\eta)=F(1-\eta)$. Because the velocity profile, wall conditions, and far-field data are symmetric about the midplane, the outer equations, interface conditions, and closure are invariant under $\mathcal S$. Since the basis satisfies $\psi_n(1-\eta)=(-1)^n\psi_n(\eta)$, reflection acts on each modal vector as $\diag[(-1)^n]$, while leaving $c$ unchanged. Therefore, a solution is symmetric about the midplane if and only if all coefficients with odd indices vanish.

For a symmetric front, $F$ is even, so $\partial_\eta F$ is odd, $\partial_\eta^2 F$ is even, and $J$, $J^2$, and $q$ are even. Because differentiation reverses parity, all cross-parity entries of $\mat A$, $\mat C$, $\mat K$, $\mat Q$, and $\mat N$ vanish. The same is true for $\mat B$ because both $\partial_\eta F$ and $\psi_j'$ reverse parity. With the modal vectors ordered with even modes first,
\begin{equation}
	\mat A,\mat B,\mat C,\mat K,\mat Q,\mat N=
	\begin{bmatrix}(\cdot)_{ee}&\mat0\\ \mat0&(\cdot)_{oo}\end{bmatrix}
	\label{eq:parity_blocks}
\end{equation}
Similarly, $T_F$ and $\Lc(T_F)$ are even, so their odd-index moments vanish, whereas the far-field vectors contain only a $\psi_0$ entry. Setting the odd-index coefficients to zero makes every odd-index equation hold identically: its matrix rows couple only to odd-index unknowns, and the far-field and closure entries vanish. Thus, symmetric flames can be computed entirely in the even subspace, halving the number of modal unknowns. Both the speed $c$ and the mean-position coefficient $f_0$ belong to this subspace. This parity cancellation also provides an implementation check: on a symmetric front, the cross-parity blocks must vanish to round-off. Larger values indicate an inconsistent basis, non-symmetric quadrature, or incorrect coefficient ordering.

\subsection{Verification}
\label{sec:verification}
The checks in \cref{app:verification} show that the solver reproduces the closed-form planar flame in plug flow to round-off, and that the flat-front and parity identities of the transform matrices hold to quadrature accuracy. The finite-domain species balance holds to round-off in every calculation, and the residual of the corresponding energy balance decreases as the number of retained closure moments increases. In the narrow-channel limit at $\Le=1$, the computed speeds agree with the constant-density Taylor-dispersion prediction based on \citet{DaouPearceAlMalki2018} for $\varepsilon\leqslant1$, which verifies the implementation in the mathematical limit of the imposed sheet model.

\section{Comparison with finite-rate channel-flame calculations}
\label{sec:validation}
Symmetric flames predicted by the model are compared with the constant-density calculations of \citet{Kurdyumov2011} and \citet{Kurdyumov2014} for freely propagating flames between adiabatic walls. The reference calculations use one-step Arrhenius chemistry with $\beta=10$, whereas the present model represents the large-activation-energy limit. As in the reference data, conversion is complete. Following the reference work, we denote the mean flow rate and propagation speed by $m\equiv U$ and $u_f\equiv u_F=-c$, respectively, and express the channel width as the reduced Damköhler number $d=\varepsilon^2$.

\citet{Kurdyumov2011} and \citet{Kurdyumov2014} solved the diffusive-thermal problem approximated by the present model: a premixed flame propagating freely through a planar channel with Poiseuille flow $u=6m\eta(1-\eta)$ and one-step chemistry described by
\begin{equation}
		\omega=\frac{\beta^2}{2\Le\,u_p^2}\,Y
		\exp\!\left[\frac{\beta(\theta-1)}{1+\gamma(\theta-1)}\right],\\
	\label{eq:kurdyumov_rate}
\end{equation}
where $\gamma=0.7$ and $\beta=10$ is the activation parameter (Zel'dovich number) of the reference model. The normalized temperature is $\theta=(T-T_{\mathrm{left}})/\gamma$. \citet{Kurdyumov2014} introduce conductive wall losses through the parameter $b_{\mathrm w}$; setting $b_{\mathrm w}=0$ recovers the adiabatic problem.

The factor $u_p$ is the planar adiabatic speed associated with the rate \cref{eq:kurdyumov_rate} when the factor $u_p^{-2}$ is omitted, scaled by its large-$\beta$ limit. It depends on $\beta$, $\gamma$, and $\Le$, and satisfies $u_p=1+O(\beta^{-1})$. For $\beta=10$, it differs from unity by up to about a quarter across the Lewis numbers considered, and approaches unity as $\beta$ increases. Because the planar speed scales with the square root of the rate coefficient, the factor $u_p^{-2}$ sets the planar speed of the reference to unity. Accordingly, each model is scaled by its own planar adiabatic speed $\hat S$ and thermal length $\hat\alpha/\hat S$, where $\hat S$ is the finite-$\beta$ planar speed in the reference work and the Frank-Kamenetskii speed $\huad$ in the present model, yielding
\begin{equation}
	d=\left(\frac{\hat h\hat S}{\hat\alpha}\right)^2,
	\qquad
	m=\frac{\hat U}{\hat S},
	\qquad
	u_f=\frac{\hat u_f}{\hat S}
	\label{eq:normalisation}
\end{equation}
where $\hat U$ is the dimensional mean velocity. Thus, equal values of $d$ and $m$ correspond to equal reduced parameters, but do not imply equal dimensional states. For a one-dimensional state with one rate coefficient, no $u_p^{-2}$ factor, one width, and one flow, the finite-$\beta$ planar speed is $u_p\huad$, whereas the reduced parameters of the reference model are $d=u_p^2\varepsilon^2$ and $m=U/u_p$. Comparing cases at equal reduced parameters therefore normalizes out the finite-$\beta$ error in the planar speed, isolating the effect of finite activation energy on the curved and sheared flame.

\begin{figure}[!t]
	\centering
	\includegraphics[width=0.5\textwidth]{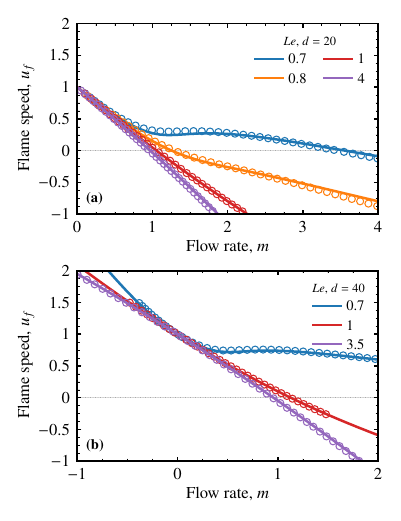}
	\caption{Speed $u_f=-c$ of the symmetric flame as a function of the flow rate for adiabatic walls. (a)~$d=20$, with the symmetric curves traced from Fig.~3 of \citet{Kurdyumov2011}; (b)~$d=40$, with the symmetric $b_{\mathrm w}=0$ curves traced from \citet{Kurdyumov2014}. Lines denote the model and open circles the reference data.}
	\label{fig:kurdyumov}
\end{figure}

With $T=1-\gamma+\gamma\theta$ and $\Tad=1$, the exponent in \cref{eq:kurdyumov_rate} is $(\beta/\gamma)(1-\Tad/T)$. At large-$\beta$, the reaction-layer burning rate at $T_F$ is proportional to $(T_F/\Tad)^2\exp[\beta\Tad(1-\Tad/T_F)/(2\gamma)]$. The prefactor $(T_F/\Tad)^2$ is equal to $\beta/\beta_F$, where $\beta_F=\beta(\Tad/T_F)^2$ is the local Zel'dovich number adjusted for the flame temperature. Aside from the planar renormalization $u_p^{-2}$ explained above, the leading normalized temperature dependence of this rate agrees with the sheet law in \cref{eq:zk}, with $\Ze=\beta=10$. The two problems also share $d=\varepsilon^2$, $m=U$, $u_f=-c$, $T_{\mathrm{left}}=0.3$, $\Tad=T_{\mathrm{right}}=1$, and adiabatic walls for $b_{\mathrm w}=0$. Apart from the planar normalization, the problems differ in the sheet limit and its ordering assumptions.

The comparison is limited to steady, symmetric flames and considers the propagation speed as a function of flow rate, along with the symmetric flashback flow rate. The latter is the flow rate at which the steady, symmetric flame is stationary relative to the walls, i.e., $u_f=0$. This flow rate is a property of the symmetric steady solution; it does not imply that flashback occurs dynamically. Stability results are outside the scope of the model. The root-mean-square differences in \cref{tab:kurdyumov} are calculated from digitized points on each symmetric curve, with the model interpolated to the digitized abscissae. All calculations use $M=M_F=10$, $N_q=64$, and $L=24$, and the flow rate is increased from $m=0$ along the symmetric solutions.

As shown in \cref{fig:kurdyumov}, the model reproduces the shape of each symmetric speed curve. Quantitative comparisons are given in \cref{tab:kurdyumov}. Agreement is best for $\Le=1$ at both widths, while the largest differences occur for $\Le=0.7$ and $0.8$ at $d=20$. For $\Le=1$ with adiabatic walls, the enthalpy is uniform and $T_F=\Tad$ along the entire front, so the closure is evaluated at its reference point. For $\Le\neq1$, however, the flame temperature varies along the front from $\Tad$. At fixed $T_F$, the large-$\beta$ rate has a relative error of $O(\beta^{-1})$, as does its logarithmic sensitivity $\mathrm{d}\ln\Lzk/\mathrm{d}T_F$, which is itself of order $\beta$. Away from the reference point, both the rate error and the ordering errors described in \cref{sec:sheet} contribute to the speed. The ordering diagnostics for these flames are reported in \cref{tab:ordering}. According to the criterion in \cref{sec:discussion}, all reference states with $\Le\neq1$ are results of the imposed sheet model, except for the state at $\Le=0.8$, which is marginal. Accordingly, the observed differences are attributed only to the combined digitization and modeling uncertainty. Separating the finite-activation-energy error from the other contributions would require a sequence of calculations in $\beta$, which is not attempted here.

\begin{table}[!t]
	\centering
	\begin{tabular}{rrrrrrr}
		\toprule
		& & \multicolumn{3}{c}{Symmetric flashback $m$} & & \multirow{3}{48pt}{$u_f$ r.m.s.\\Difference}\\
		\cmidrule{3-5}
		Case & $\Le$ & Reference & Model & Difference & & \\
		\midrule
		$d=20$ & $4$ & 0.957 & 0.970 & $+0.013$ & & $0.015$\\
		 & $1$ & 1.054 & 1.054 & $0.000$ & & $0.003$\\
		 & $0.8$ & 1.294 & 1.257 & $-0.037$ & & $0.029$\\
		 & $0.7$ & 3.458 & 3.558 & $+0.100$ & & $0.026$\\[3pt]
		$d=40$ & $3.5$ & 0.950 & 0.957 & $+0.007$ & & $0.010$\\
		 & $1$ & 1.128 & 1.129 & $+0.001$ & & $0.002$\\
		 & $0.7$ & --- & --- & --- & & $0.011$\\
		 \bottomrule
	\end{tabular}
	\caption{Symmetric flames of the model against \citet{Kurdyumov2011} and \citet{Kurdyumov2014} (adiabatic walls, $\beta=\Ze=10$, $\gamma=0.7$). Root-mean-square differences of the speed $u_f$ are taken over all digitized points of the symmetric curves within the computed range of $m$, with the model interpolated linearly from a spacing of $0.1$ in $m$. The symmetric flashback flow rate is that at which $u_f=0$ on the symmetric steady branch. For $d=40$ and $\Le=0.7$, the symmetric flame propagates upstream ($u_f>0$) in the entire range covered by both calculations, and hence the flashback flow rate is not defined.
	}
	\label{tab:kurdyumov}
\end{table}

\section{The Poiseuille base case}
\label{sec:results}
The base case is a freely propagating flame between adiabatic walls under full Poiseuille flow. The parameters are $\Le=0.5$, $\varepsilon=3$, $\Ze=8$, $\gamma=0.8$, $\Tad=1$, $T_{\mathrm{left}}=0.2$, and $T_{\mathrm{right}}=1$ (i.e., $\Ze\varepsilon=24$). The mean flow rate $U$ is the control parameter. Symmetric flames are computed in the even subspace by increasing $U$ from $U=0$, where the flame is planar. Unless otherwise stated, $M=M_F=10$, $N_q=64$, and $L=16$. The collocation and boundary tolerances are $10^{-6}$ and $10^{-8}$, respectively.

\begin{figure}[b]
	\centering
	\includegraphics[width=0.5\textwidth]{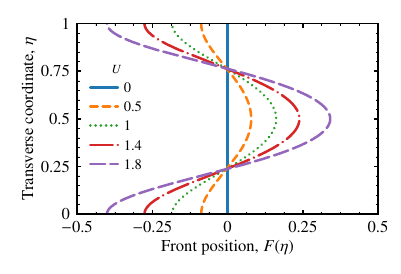}
	\caption{Fronts of the symmetric solution for $U=0$, $0.5$, $1$, $1.4$ and $1.8$. Both endpoint slopes vanish; each front is symmetric about the midplane $\eta=1/2$.
	}
	\label{fig:fronts}
\end{figure}

\subsection{Fronts and resolved fields}
\label{sec:fields}
\begin{figure}[t]
	\centering
	\includegraphics[width=0.5\textwidth]{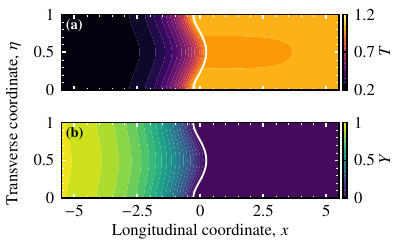}
	\caption{Modal reconstruction of the symmetric solution at $U=1.4$ in physical coordinates. Flame front shown as a white curve.
	(a)~Temperature; (b)~deficient-reactant mass fraction.}
	\label{fig:fields}
\end{figure}

Symmetric flame fronts are shown in \cref{fig:fronts}. At $U=0$, the flame is planar and propagates upstream at a speed $c$ close to $-1$. As $U$ increases, the Poiseuille profile pushes the front midplane downstream, increasing the front curvature. The speed $c$ also increases with $U$, changing sign between $U=1$ and $1.4$. Beyond this point, the flame is blown downstream. The state at $U=1.4$ serves as the reference state for the base case; its reconstructed fields are shown in \cref{fig:fields}. The flame temperature varies by less than \SI{10}{\percent} along the front. However, due to the exponential sensitivity in \cref{eq:zk}, the local burning rate varies by almost a factor of two.

\subsection{Burning rate, front area and local burning strength}
\label{sec:burning}
\begin{figure}[t]
	\centering
	\includegraphics[width=\textwidth]{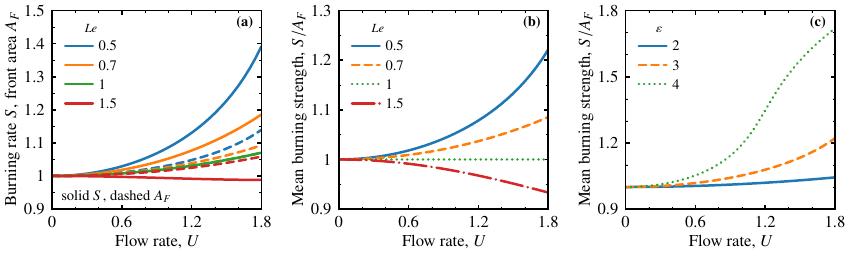}
	\caption{Burning rate and front area of the symmetric flame, with $\varepsilon=3$ unless stated, $\Ze=8$, $\gamma=0.8$, $M=M_F=12$, $L=24$. (a)~Burning rate $S=U-c$ (solid) and front area $A_F$ (dashed) against the flow rate $U$ for $\Le=0.5$, $0.7$, $1$ and $1.5$; (b)~mean burning strength $S/A_F$ for the same Lewis numbers; (c)~$S/A_F$ for $\varepsilon=2$, $3$ and $4$ at $\Le=0.5$.}
	\label{fig:burning}
\end{figure}

The burning rate of the symmetric flame is the reactant consumption rate per unit time and channel width. For complete conversion, it is given by $S\equiv U-c$ in units of the planar flame. The finite-domain species balance (\cref{eq:conservation}) yields,

\begin{equation}\label{eq:burning_identity}
    S=U-c=\int_0^1J\Ld\dd\eta-\delta_L,
    \quad
    A_F=\int_0^1J\dd\eta
\end{equation}
where $\delta_L=-\Le^{-1}\int_0^1J^2\,\partial_sY(-L,\eta)\dd\eta$ is the diffusive species flux entering the inlet boundary $s=-L$ under uniform inlet conditions, and $A_F$ is the front area, defined as the sheet arclength per unit gap height. Thus, $S/A_F$ represents the arclength-averaged local burning strength, with corrections due to $\delta_L$ and the weighted mismatch. For $\Le=1$, the flame temperature is uniform and $\Lc=1$, so $S=A_F$ for the continuum problem on an unbounded domain. In the discrete problem on a finite domain, $\delta_L$ and the closure projection introduce small corrections. Deviations of $S/A_F$ from unity distinguish thermal changes in local burning from geometric growth of the front. At the resolution shown in \cref{fig:burning}, and for the other base-case parameters, $\delta_L$ is negligible and $S/A_F=1$ at $\Le=1$.

The burning rate and front area for four Lewis numbers are shown in \cref{fig:burning}a, and the corresponding mean burning strength is shown in \cref{fig:burning}b. For all Lewis numbers, the front area increases with flow rate and depends only weakly on $\Le$. Burning strength increases with $U$ for $\Le<1$ and decreases when $\Le>1$. As a result, the burning rate of the $\Le=0.5$ flame grows much faster than its area, whereas the rate for the $\Le=1.5$ flame falls slightly below its planar value despite the increase in area. Values at $U=1.8$ are listed in \cref{tab:burning}. For $\Le=0.5$ and $1.5$, the change in burning strength exceeds the growth in front area; for $\Le=0.7$, the two contributions are comparable. In the cases studied, the Lewis number affects the burning rate of the curved flame mainly through local burning strength, with only a weak effect on front area.

The change in burning strength is associated with the departure of the flame temperature at the walls, where the front meets the wall orthogonally and is convex toward the fresh gas, i.e., $\kappa<0$. By contrast, the front is convex toward the burned gas at the midplane. For $\Le<1$, both flame temperature and reaction strength increase at the walls and decrease at the midplane, as shown in \cref{tab:burning}. This distribution is consistent with the classical diffusive-thermal mechanism: when $\Le<1$, reactant diffusion focused on a front convex toward the fresh gas outweighs the defocused heat loss. For $\Le=1.5$, the distribution is reversed: flame temperature decreases at the walls and increases at the midplane. Because the rate depends exponentially on $T_F$, the change in strength at the walls is larger than the opposite change at the midplane, so the arclength average shifts in the same direction as the wall value. However, the wall and midplane values do not show where the arclength integral accumulates; therefore, the net change cannot be attributed to a wall region. The signs of these departures are consistent with classical preferential-diffusion behavior \citep{DaouMatalon2001}. The new result is the quantified balance between the front-area and burning-strength contributions within the present model and parameter range.

The effect of channel width at $\Le=0.5$ is shown in \cref{fig:burning}c. The burning strength remains close to unity for $\varepsilon=2$, but departs more significantly from unity for $\varepsilon=4$. At $\varepsilon=4$, the model predicts that the speed $c$ decreases with $U$ above $U\approx0.95$, i.e., the burning rate increases faster than the flow rate, and the flame propagates faster relative to the wall. This state converges with modal refinement. However, the temperature departure reported in \cref{tab:ordering} exceeds unity at $\varepsilon=4$, and the convection and matching ratios are the largest in the base family. Therefore, the state at $\varepsilon=4$ is presented as a result of the imposed sheet model. The decrease of $c$ with $U$ is also a feature of that model and has not been independently validated.

\begin{table}[!b]
	\centering
	\begin{tabular}{cccccccc}
		\toprule
		$\Le$ & $\varepsilon$ & $S$ & $A_F$ & $S/A_F$ & $T_F$ (wall, midplane) & $\Lc$ (wall, midplane) & $\kappa$ (wall)\\
		\midrule
		1.5 & 3 & 0.988 & 1.059 & 0.933 & 0.956, 1.018 & 0.73, 1.13 & $-2.07$\\
		1   & 3 & 1.070 & 1.070 & 1.000 & 1.000, 1.000 & 1.00, 1.00 & $-1.91$\\
		0.7 & 3 & 1.186 & 1.093 & 1.085 & 1.042, 0.986 & 1.33, 0.90 & $-1.94$\\
		0.5 & 3 & 1.392 & 1.140 & 1.221 & 1.094, 0.971 & 1.84, 0.81 & $-2.15$\\
		0.5 & 2 & 1.072 & 1.028 & 1.044 & 1.029, 0.987 & 1.22, 0.91 & $-1.52$\\
		0.5 & 4 & 2.641 & 1.536 & 1.719 & 1.203, 0.925 & 3.37, 0.57 & $-2.19$\\
	\bottomrule
	\end{tabular}
	\caption{Burning rate, front area, mean burning strength, and wall and midplane values of the flame temperature and reaction strength at $U=1.8$ ($\Ze=8$, $\gamma=0.8$, $M=M_F=12$, $L=24$).}
	\label{tab:burning}
\end{table}

\section{Discussion}
\label{sec:discussion}
The reduction retains longitudinal convection due to the sheared profile, longitudinal and transverse diffusion, all metric derivatives introduced by the graph transformation, and transverse variations in flame temperature and reaction strength. However, the velocity field is prescribed, and density is constant, whereas thermal expansion has a first-order effect on flame propagation in narrow channels and on the conditions for non-symmetric propagation \citep{ShortKessler2009,Dejoan2019}. Non-symmetric solutions and the stability of the computed flames are beyond the scope of this work, and the single-valued front cannot represent overhanging fronts.

\Cref{eq:zk} is the leading-order locally planar closure, which is valid under the ordering in \cref{sec:sheet} and the conditions in \cref{eq:sheet_validity,eq:sheet_order}. Three regimes can be distinguished. If the gap is small compared with the flame thickness, Taylor dispersion reduces the problem to one longitudinal dimension \citep{PearceDaou2014,DaouPearceAlMalki2018}. When the gap is comparable to the reaction-zone thickness, the thick-reaction-zone model of \citet{RajamanickamDaou2023} applies. The present formulation addresses the intermediate regime, $\Ze\,\varepsilon\gg1$, where the preheat field is resolved in two dimensions and the reaction zone is thin. This channel-scale condition holds for the Poiseuille calculations in \cref{sec:results} and for the comparison with \citet{Kurdyumov2011,Kurdyumov2014}, where $\Ze\,\varepsilon$ is at least 16. However, the narrow-channel runs with $\varepsilon\leqslant1$ in \cref{sec:verification} do not satisfy this condition and therefore verify only the mathematical limit of the model.

The curvature, convection, and matching ratios, together with the temperature departure $\Ze|T_F-\Tad|$, are reported in \cref{tab:ordering} for the largest flow rate in each computed family. The tangential ratio is much smaller than the others in every case and is therefore omitted. In the base case, all three ratios and the temperature departure increase with flow rate. At the largest flow rate, the three ratios are comparable to or greater than $\Ze^{-1}$, whereas the radius of curvature at the walls is only a few reaction-zone thicknesses. Consequently, the local near-wall structure is less constrained than the speed convergence in \cref{sec:solver} might suggest. As a working criterion, states with $\Ze|T_F-\Tad|>1$ are presented as results of the imposed sheet model: the base family at $\varepsilon=4$ and all reference states with $\Le\neq1$, except for $\Le=0.8$ at $d=20$. The remaining strongly sheared states -- i.e., the base states at the largest flow rates and the reference state at $\Le=0.8$ -- are considered marginal; agreement in their global speeds does not define the accuracy of the local wall temperature or curvature. Because order symbols do not specify coefficients, these ratios indicate modeling uncertainty but cannot be used as error estimates or to define a sharp boundary of validity.

\begin{table}[t]
	\centering
	\begin{tabular}{lcccc}
		\toprule
		State & $|\kappa|/\Ze$ & Convection & Matching & $\Ze\,|T_F-\Tad|$\\
		\midrule
		Base, $U=1.8$ & 0.27 & 0.29 & 0.11 & 0.75\\
		Base, $\Le=1.5$, $U=1.8$ & 0.26 & 0.35 & 0.12 & 0.35\\
		Base, $\varepsilon=4$, $U=1.8$ & 0.27 & 0.44 & 0.17 & 1.63\\[3pt]
		$d=20$, $m=4$, $\Le=0.7$ & 0.37 & 0.59 & 0.16 & 1.37\\
		$d=20$, $m=4$, $\Le=0.8$ & 0.40 & 0.52 & 0.09 & 0.96\\
		$d=20$, $m=4$, $\Le=4$ & 0.86 & 1.28 & 0.84 & 2.47\\[3pt]
		$d=40$, $m=2$, $\Le=0.7$ & 0.19 & 0.36 & 0.12 & 1.04\\
		$d=40$, $m=2$, $\Le=3.5$ & 0.25 & 0.63 & 0.68 & 2.01\\
		\bottomrule
	\end{tabular}
	\caption{Ordering diagnostics of the sheet closure, maximized along the front. The curvature ratio $|\kappa|/\Ze$ is that of \cref{eq:sheet_validity}. The convection ratio, $\max(1,\Le)|q\,n_x|/\Ze$, is largest at the midplane, and the matching ratio, $|\partial_nT^+|/|\partial_nT^-|$, is largest at the wall. The temperature departure $\Ze|T_F-\Tad|$ uses the reference temperature $\Tad$ of \cref{eq:zk}. The base case has $\Ze=8$ ($\Ze^{-1}=0.125$), and the reference states have $\Ze=10$. States with $\Le=1$ are not listed. The base states with a changed $\Le$ or $\varepsilon$ use the settings of \cref{fig:burning}. For the planar flame, the convection ratio is $\max(1,\Le)/\Ze$, and the matching ratio and temperature departure are zero.}
	\label{tab:ordering}
\end{table}

\section{Conclusions}
\label{sec:conclusions}
A reduced formulation has been developed for the steady, two-dimensional flame-sheet problem of premixed flames that propagate freely between adiabatic walls. In a front-attached coordinate system, the reaction sheet forms a coordinate line for any single-valued front. A transverse integral transform using a fixed orthonormal basis derived from the diffusion operator confines shear and curvature effects to small coupling matrices. The transformed system produces a compact two-point boundary-value problem, with each steady flame computed in a fraction of a second on a single processor thread.

The implementation reproduces the closed-form planar flame, the finite-domain species and energy balances, and the Taylor-dispersion limit of the sheet model. Symmetric flame speeds agree with the finite-rate calculations of \citet{Kurdyumov2011} and \citet{Kurdyumov2014} within the bounds of digitization and modeling uncertainty, with the closest agreement at a unit Lewis number. The ordering diagnostics identify states that result from the imposed sheet model and those that are marginal.

Parameter sweeps decompose the burning rate of the symmetric flame into contributions from the front area and mean burning strength. In the cases studied, the front area increases moderately with flow rate and depends only weakly on the Lewis number. In contrast, burning strength increases when the Lewis number is below unity and decreases when it is above unity. This shift becomes more pronounced as the channel width increases and is associated with a change in flame temperature at the walls, where the front is convex toward the fresh gas, consistent with classical preferential diffusion.

\section*{Declaration of competing interest}
The author declares that they have no known competing financial interests or personal relationships that could have appeared to influence the work reported in this paper.

\section*{Acknowledgments}
This work was supported by the donors of the ACS Petroleum Research Fund under Undergraduate New Investigator Grant 65893-UNI9.

\section*{Declaration of generative AI and AI-assisted technologies in the manuscript preparation process}
The author acknowledges the use of Claude (Anthropic), a large language model assistant, for proofreading the manuscript, for assistance in developing the numerical code, and for general improvements to the code.
After using this tool/service, the author reviewed and edited the content as needed and takes full responsibility for the content of the published article.

\section*{Data availability}
The data that support the findings of this study are available from the corresponding author upon reasonable request.

\begin{appendices}
\crefalias{section}{appendix}
\crefalias{subsection}{subappendix}
\counterwithin{equation}{section}

\section{Derivation of the transformed operator}
\label{app:transform}
Let $s=x-F(\eta)$ and write $Z(x,\eta)=\widehat Z(s,\eta)$. By the chain rule, $\partial_x|_\eta=\partial_s|_\eta$ and $\partial_\eta|_x=\partial_\eta|_s-\partial_\eta F\,\partial_s$. Applying the second operator twice yields the second derivative at fixed $x$ as
\begin{equation}
	\left.\partial_\eta^2Z\right|_x
	=\partial_\eta^2 Z-2\partial_\eta F\,\partial_s\partial_\eta Z
	+(\partial_\eta F)^2\partial_s^2 Z-\partial_\eta^2 F\,\partial_s Z
	\label{eq:etaeta}
\end{equation}
Substituting into $\nabla^2_\varepsilon=\partial_x^2 +\varepsilon^{-2}\partial_\eta^2$ yields \cref{eq:transformed_laplacian}, since $1+(\partial_\eta F)^2/\varepsilon^2=J^2$.

\section{Interface conditions in front-attached coordinates}
\label{app:interface}
Using the scaled gradient defined as $\nabla_\varepsilon Z = (\partial_x Z, \varepsilon^{-1}\partial_\eta Z|_x)$, the normal derivative in the attached coordinates is obtained from \cref{eq:metric} as
\begin{equation}
	\frac{\partial Z}{\partial n}
	=\frac{1}{J}\left(J^2\partial_s Z-\frac{\partial_\eta F}{\varepsilon^2}\partial_\eta Z\right)
	\label{eq:normal_derivative}
\end{equation}
where $\partial_\eta Z$ is evaluated at fixed $s$. If $Z$ is continuous across the sheet, then its tangential derivative is continuous as well, so the second term cancels in the jump, yielding
\begin{equation}
	\left[\frac{\partial Z}{\partial n}\right]^+_-=J(\eta)\left[\partial_s Z^+-\partial_s Z^-\right]
	\label{eq:normal_jump}
\end{equation}
Because the sheet condition sets $Y^-(0,\eta)=Y_d$ uniformly along the front, its tangential derivative vanishes: $\partial_nY^-=J\partial_s Y^-$. This gives the diffusive consumption rate in \cref{eq:lambda_d}. The modal jump condition in \cref{eq:temp_jump_modal} follows by applying \cref{eq:normal_jump} to the temperature term in the heat-flux jump of \cref{eq:jumps}, then projecting onto the basis.

\begin{table}[t]
	\centering
	\begin{tabular}{@{}>{\raggedright\arraybackslash}p{0.5\textwidth}r@{}}
		\toprule
		Item & Scalar count\\
		\midrule
		First-order differential state & $6M$\\
		Gas far-field and interface conditions & $6M$\\
		Unknown global parameters & $M_F$\\
		Chemistry transform-moment (free-boundary) conditions & $M_F$\\
		\bottomrule
	\end{tabular}
	\caption{Dimension count of the freely propagating problem.}
	\label{tab:count}
\end{table}

\section{The first-order system and residual count}
\label{app:bvp}
The upstream and downstream branches are mapped, respectively, to the computational interval $0 \leqslant \tau \leqslant 1$ by $s^-(\tau)=L(\tau-1)$ and $s^+(\tau)=L\tau$. Defining $\vect p=\mathrm{d}_s\vect y$ and $\vect b^\pm=\mathrm{d}_s\vect a^\pm$, the state,
\begin{equation}
	\vect z(\tau)=\left[\vect y,\ \vect p,\ \vect a^-,\ \vect b^-,\
	\vect a^+,\ \vect b^+\right]^\trans\in\R^{6M}
	\label{eq:state}
\end{equation}
satisfies the first-order system derived from \cref{eq:species_modal} and \cref{eq:temperature_modal}. Using $\mathrm{d}/\mathrm{d}\tau=L\,\mathrm{d}/\mathrm{d}s$ on either branch, this system is given by,
\begin{equation}
	\begin{aligned}
		&\frac{\mathrm{d}\vect y}{\mathrm{d}\tau}=L\vect p,\\
		&\frac{\mathrm{d}\vect p}{\mathrm{d}\tau}=
			L\mat A^{-1}\!\left\{
				\left[\Le\mat Q+2\mat B+\mat C\right]\vect p+\mat K\vect y
			\right\},\\
		&\frac{\mathrm{d}\vect a^\pm}{\mathrm{d}\tau}=L\vect b^\pm,\\
		&\frac{\mathrm{d}\vect b^\pm}{\mathrm{d}\tau}=
			L\mat A^{-1}\!\left\{
				\left[\mat Q+2\mat B+\mat C\right]\vect b^\pm +\mat K\vect a^\pm
			\right\}
	\end{aligned}
	\label{eq:first_order}
\end{equation}
The gas-field conditions are given by,
\begin{equation}
	\begin{gathered}
		\vect y(-L)-\vect e_0=\vect0, \qquad
		\vect y(0)-Y_d\vect e_0=\vect0, \\
		\vect a^-(-L)-\vect a_{-\infty}=\vect0, \qquad
		\vect a^+(L)-\vect a_{+\infty}=\vect0, \\
		\vect a^+(0)-\vect a^-(0)=\vect0, \\
		\mat N\left[\vect b^+(0)-\vect b^-(0)\right]+\gamma\vect\lambda=\vect0
	\end{gathered}
	\label{eq:gas_bc}
\end{equation}
Together with the far-field vectors from \cref{sec:transforms} and the modal vector $\vect e_0$ for the uniform fresh-gas field, these conditions yield $6M$ residuals. The free-boundary residuals are the $M_F$ chemistry moments in \cref{eq:chemistry_moments}, and the $M_F$ unknown global parameters are those in \cref{eq:parameters}. As shown in \cref{tab:count}, the dimension count is square for the full index sets and remains square when only even indices are retained for symmetric flames (\cref{sec:parity}).

When $M_F=M$ and the front test functions satisfy $\chi_k=\psi_k$, the chemistry moments in \cref{eq:chemistry_moments} can be written in matrix form,
\begin{equation}
	-\frac{1}{\Le}\mat N\vect y'(0)-\vect\lambda=\vect 0
	\label{eq:chemistry_equal}
\end{equation}
where $\mat N$ and $\vect\lambda$ are the same as those in \cref{eq:temp_jump_modal}. When $M_F\neq M$, the moments are evaluated at the quadrature nodes, and the required rectangular cross-transform is constructed from the two bases.

\section{Analytic Poiseuille transform matrix}
\label{app:qmatrix}
The basis functions are defined as $\psi_n(\eta)=r_n\cos(k_n\eta)$, where $k_n=n\pi$, $r_0=1$, and $r_n=\sqrt2$ for $n\geqslant1$. The kernel is defined as
\begin{equation}
		{\cal S}(k)=\int_0^1\eta(1-\eta)\cos(k\eta)\dd\eta
		= \begin{cases}
			\dfrac{2\sin k}{k^3}-\dfrac{1+\cos k}{k^2}, & k\neq0,\\[1.6ex]
			\dfrac16, & k=0
		\end{cases}
	\label{eq:Skernel}
\end{equation}
Because every wavenumber is an integer multiple of $\pi$, as are all their sums and differences, \cref{eq:Skernel} reduces to,
\begin{equation}
	{\cal S}(j\pi)=
	\begin{cases}
		1/6, & j=0,\\
		-2/(j^2\pi^2), & j\ \text{even},\ j\geqslant2,\\
		0, & j\ \text{odd}.
	\end{cases}
	\label{eq:Sinteger}
\end{equation}
Applying the product-to-sum identity $2\cos A\cos B=\cos(A-B)+\cos(A+B)$, the integral $I_{mn}=\int_0^1\eta(1-\eta)\psi_m\psi_n\dd\eta$ from \cref{eq:Q_analytic} can be written as
\begin{equation}
	I_{mn}=\frac{r_mr_n}{2}
	\left[{\cal S}(k_m-k_n)+{\cal S}(k_m+k_n)\right]
	\label{eq:Ianalytic}
\end{equation}
which also holds for the constant mode. If $m+n$ is odd, then $k_m\pm k_n$ are both odd multiples of $\pi$, so both kernels vanish by \cref{eq:Sinteger}, yielding $I_{mn}=0$. Therefore, the cross-parity blocks of $\mat Q$ vanish as an algebraic identity, and no separate parity argument is needed. This is the discrete counterpart of the block structure in \cref{eq:parity_blocks}.

\section{Verification}
\label{app:verification}
This section verifies the implementation against the closed-form planar flame, the narrow-channel Taylor-dispersion limit, and the finite-domain species and energy balance equations.

\subsection{Planar flame and flat-front identities}
\label{sec:planar}
For plug flow, $U=0$, $\Le=1$, and a free flame computed using one gas mode and one front mode, the upstream solution is $Y^-=1-e^{s}$ and $T^-=T_u+\gamma e^{s}$, yielding $\Ld=1$, $T_F=\Tad$, and $\Lzk=1$. On the truncated domain, the solver reproduces the closed-form speed to round-off, and this speed approaches $c=-1$ exponentially with $L$. The orthonormality, the flat-front identities $\mat A=\mat I$, $\mat B=\mat C=\mat0$, the analytic $\eta(1-\eta)$ matrix, and the parity cancellation also hold to quadrature accuracy. The cross-parity transform entries remain at round-off on the curved symmetric fronts of \cref{sec:validation,sec:results}.

\subsection{Taylor-dispersion coefficient}
\label{sec:taylor}
For the peak-normalized profile $\tilde u=4\eta(1-\eta)$ and zero-mean shear $g=\tilde u-\tfrac23$, only the even Neumann modes contribute, with $g_{2n}=-2\sqrt2/(n^2\pi^2)$. The Neumann cell problem, $\Phi''=g$ with $\Phi'(0)=\Phi'(1)=0$ and zero mean, therefore gives, by Parseval,
\begin{equation}
	-\int_0^1g\Phi\dd\eta
	=\frac{2}{\pi^6}\sum_{n\geqslant1}\frac{1}{n^6}
	=\frac{2}{945}\equiv\Gamma_*
	\label{eq:taylor_coeff}
\end{equation}
which the implementation reproduces from the partial sum of the series. The corresponding effective diffusivities at constant density and the effective Lewis number are
\begin{equation}
		\frac{\hat\alpha_{\mathrm{eff}}}{\hat\alpha}=1+\Gamma_*\Pe^2,
		\quad
		\frac{\hat D_{\mathrm{eff}}}{\hat D}=1+\Gamma_*\Pe^2\Le^2,
		\quad
		\Le_{\mathrm{eff}}=\Le\,\frac{1+\Gamma_*\Pe^2}{1+\Gamma_*\Pe^2\Le^2}
	\label{eq:Le_eff}
\end{equation}
where $\Pe=\tfrac32U\varepsilon$ is based on the peak velocity and full channel height, and $\Gamma_*$ is 8/945 when defined using the half-height. These expressions specialize \citet{DaouPearceAlMalki2018} to the constant-density case, with $\Le_{\mathrm{eff}}\to\Le^{-1}$ as $\Pe\to\infty$. The factor $\Le^2$ arises because the shear-to-species Péclet number is $\Pe\Le$.

\subsection{Narrow-channel limit}
\label{sec:narrow}
For $\Le=1$ with adiabatic walls, the enthalpy $T+\gamma Y$ is uniform, giving $T_F=\Tad$. This remains true on the truncated domain if the species and thermal jumps are projected onto the same modal space, i.e., if $ M_F=M$. The enthalpy then satisfies a single transport equation using the same basis on both sides, and its normal flux is conserved by the projected jump conditions, \cref{eq:jumps}. Its boundary values at $s=\pm L$ are also equal, by \cref{eq:farfield_link}. The leading-order narrow-channel result is $u_F+U=1$, while the Taylor-dispersion correction \cref{eq:Le_eff} predicts $u_F+U=\sqrt{1+\Gamma_*\Pe^2}$. The model matches this prediction to $10^{-4}$ for $\varepsilon\leqslant1$ and up to $U=3$. At $\varepsilon=2$, it departs slightly from the prediction because of higher-order terms in $\varepsilon^2U^2$; this departure tests the coupled nonzero transverse modes. The values of $\Ze$ and $\gamma$ do not affect the leading-order result at $\Le=1$. However, for $\Ze=6.8$ and $\varepsilon\leqslant1$, the reaction zone is not thin relative to the gap. These runs therefore verify the implementation in the mathematical limit of the imposed sheet model, but do not validate it for a physical narrow-channel flame or for the curved $\Le\neq1$ flames in \cref{sec:results}.

\subsection{Finite-domain conservation}
\label{sec:conservation}
Writing the species equation in divergence form and integrating across the channel at fixed $s$ yields the finite-domain balance,
\begin{equation}
	\begin{gathered}
		\int_0^1\mathcal F_s(-L,\eta)\dd\eta
		=\int_0^1J(\eta)\Ld(\eta)\dd\eta+Y_d\int_0^1q\dd\eta,\\
		\mathcal F_s=qY-\frac{1}{\Le}\left(J^2\partial_s Y-\frac{\partial_\eta F}{\varepsilon^2}\,
		\partial_\eta Y\right)
	\end{gathered}
	\label{eq:conservation}
\end{equation}
Here, the last term represents the residual reactant convected through the sheet; it vanishes for the complete conversion assumed in the main text. This identity uses the actual fluxes at the truncated boundaries and holds to roundoff in every calculation. However, because it follows from the same modal transport equations and uniform sheet value, it serves only as a consistency check of those equations and does not test the chemistry or heat release. The upstream flux is replaced by its limit only after domain independence has been attained, yielding $(1-Y_d)(U-c)=\int_0^1J\Ld\dd\eta$.

\subsection{Energy balance}
\label{sec:energy}
The coupling between heat release and the closure is evaluated using the corresponding energy balance over the truncated domain,
\begin{equation}\label{eq:energy_balance}
    \begin{gathered}
        \mathcal G_T(L)-\mathcal G_T(-L)=\gamma\int_0^1J\Lc\dd\eta,\\
        \mathcal G_T=\int_0^1\left[qT-\left(J^2\partial_sT-\frac{\partial_\eta F}{\varepsilon^2}\,\partial_\eta T\right)\right]\dd\eta
    \end{gathered}
\end{equation}
which uses the actual diffusive fluxes at $s=\pm L$ and the physical heat release weighted by $J$. The transport part of this balance holds for the modal system since $B_{0j}+C_{0j}=0$. Its residual quantifies how well the projected heat-flux jump \cref{eq:temp_jump_modal} reproduces the physical heat release. Under refinement, the residual remains at the level set by the gas resolution, even as $M_F$ decreases. The remaining error in the coupled problem comes from projecting the closure onto $M_F$ moments and decreases as $M_F$ increases.

\section{A prescribed residual-reactant sheet law}
\label{sec:leakage}
The main text assumes complete conversion ($Y_d=0$). This section presents an optional extension for a prescribed post-flame reactant fraction ($Y_d>0$) and examines its effect on the base case in \cref{sec:results}.

\subsection{The sheet law}
\label{sec:leakage_law}
In the one-dimensional microtube model of \citet{Schoegl2019}, incomplete conversion was represented by a post-flame reactant fraction. Here, the residual fraction is introduced as an optional, explicitly prescribed phenomenological sheet law rather than derived from the irreversible Arrhenius inner problem \cref{eq:inner}. For $Y_d=\delta r$, with $r>0$, matching to a uniform burned gas would require $\mathcal Y_0\to r$ with vanishing slope. However, the first-order rate approaches a positive constant, so $\Le^{-1}\partial_N^2\mathcal Y_0=\Omega_0$ cannot support such a plateau. Thus, a residual of order $\delta$ leaves reaction at leading inner order unless the kinetics are modified.

The law used here describes a truncated reaction: the first-order Arrhenius rate applies for $Y>Y_d$ and is set to zero at $Y=Y_d$. This cutoff halts the reaction at a residual fraction without modeling the mechanism that causes the arrest. As in the case of complete conversion, the burned-side matching slope is assumed to be $O(\Ze^{-1})$. Under these assumptions, $\Theta_0=-(\gamma/\Le)(\mathcal Y_0-r)$ in the layer, and no reaction occurs on the plateau $\mathcal Y_0=r$. Integrating the species equation from the burned side to the preheat side multiplies the reaction strength by the factor
\begin{equation}\label{eq:leakage_factor}
    \begin{gathered}
        H(T_F)=\left[1+Y_d\,\frac{\Ze}{\Le}
        \left(\frac{\Tad}{T_F}\right)^{2}\right]^{1/2},\\
        \Lc(T_F)=H(T_F)\,\Lzk(T_F)
    \end{gathered}
\end{equation}
The factor is relevant in the distinguished limit $Y_d\Ze=O(1)$, and larger residual fractions lie outside the inner scaling. Setting $Y_d=0$ recovers the complete-conversion closure of the main text, with $H=1$ and $\Lc=\Lzk$. The closure strength $\Lc$ in \cref{eq:leakage_factor} replaces $\Lzk$ in the interface conditions \cref{eq:temp_jump_modal,eq:chemistry_moments}. Because the residual fraction $Y_d$ is prescribed, the model neither predicts nor explains incomplete conversion, and all results for $Y_d>0$ are conditional on this prescription.

Two consequences follow for the outer problem. The burned gas carries the uniform value $Y_d$, which satisfies the downstream species equation and both Neumann wall conditions identically, so no downstream species branch is needed. Because $Y^-(0,\eta)=Y_d$ is uniform along the front, its tangential derivative on the sheet vanishes, leaving the diffusive consumption \cref{eq:lambda_d} unchanged. Heat release follows from the same consumption via \cref{eq:jumps}, and the burned-gas temperature for a planar adiabatic flame is $\Tu+\gamma(1-Y_d)$. In the transformed problem, only the sheet residual $\vect y(0) = Y_d\vect e_0$ in \cref{eq:gas_bc} and the factor $H$ in the chemistry moments and temperature jump change. The far-field link \cref{eq:farfield_link} and the species balance \cref{eq:conservation} already include $Y_d$ and remain unchanged.

\subsection{Sensitivity to a prescribed post-flame reactant fraction}
\label{sec:leakage_results}
In the distinguished limit $Y_d\Ze=O(1)$, a prescribed residual reactant fraction $Y_d$ is incorporated through the post-flame value and the factor $H$ in the truncated-reaction law \cref{eq:leakage_factor}. The computations in this subsection implement this prescription; they do not predict incomplete conversion. For a planar adiabatic flame, the model reproduces the exact finite-domain solution of the same law to round-off in both speed and $T_F$. The burned temperature is $\Tu+\gamma(1-Y_d)$. This agreement verifies the implementation of the law, not the law itself.

\begin{figure}[t]
	\centering
	\includegraphics[width=0.5\textwidth]{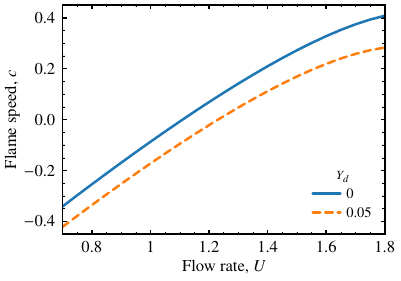}
	\caption{Effect of a prescribed post-flame reactant fraction, introduced through the truncated-reaction law \cref{eq:leakage_factor}, on the symmetric flame in Poiseuille flow ($\Le=0.5$, $\varepsilon=3$, adiabatic walls). Flame speed $c$ versus flow rate $U$ for $Y_d=0$ and $0.05$. $M=M_F=12$, $L=16$.}
	\label{fig:leakage}
\end{figure}

The symmetric speed for the Poiseuille-flow base case with $Y_d=0.05$ (i.e., $Y_d\Ze=0.4$) is compared with the speed for complete conversion in \cref{fig:leakage}. With this prescription, the residual fraction decreases $c$ across the full range of computed flow rates, and the flame propagates faster relative to the wall. The difference grows with $U$, reaching about $0.1$ at $U=1.4$, and thereby increases the flow rate at which the flame is blown downstream. This difference is much larger than the numerical error reported in \cref{sec:solver}. The ordering ratios for the $Y_d=0.05$ states also remain close to those for complete conversion. The closure introduces two competing effects: the residual fraction lowers the burned temperature and, consequently, $T_F$, while the factor $H$ increases the burning rate at a given $T_F$. This increase is greater at lower $T_F$ because of the factor $(\Tad/T_F)^2$. In the cases studied, the faster propagation is consistent with the effect of $H$ outweighing that of the lower flame temperature. This net effect is specific to the prescribed law and is not a general prediction for channels with incomplete conversion.

\end{appendices}

\bibliographystyle{unsrtnat}
\bibliography{refs}

\begin{thebibliography}{39}
\providecommand{\natexlab}[1]{#1}
\providecommand{\url}[1]{\texttt{#1}}
\expandafter\ifx\csname urlstyle\endcsname\relax
  \providecommand{\doi}[1]{doi: #1}\else
  \providecommand{\doi}{doi: \begingroup \urlstyle{rm}\Url}\fi

\bibitem[Jim\'enez and Kurdyumov(2017)]{JimenezKurdyumov2017}
C.~Jim\'enez and V.~N. Kurdyumov.
\newblock Propagation of symmetric and non-symmetric lean hydrogen--air flames
  in narrow channels: Influence of heat losses.
\newblock \emph{Proceedings of the Combustion Institute}, 36\penalty0
  (1):\penalty0 1559--1567, 2017.
\newblock \doi{10.1016/j.proci.2016.06.066}.

\bibitem[Mej\'{\i}a-Botero and Almarcha(2026)]{MejiaBoteroAlmarcha2026}
C.~Mej\'{\i}a-Botero and C.~Almarcha.
\newblock Experimental study of symmetry breaking in premixed flame propagation
  in narrow gaps.
\newblock \emph{Combustion and Flame}, 286:\penalty0 114837, 2026.
\newblock \doi{10.1016/j.combustflame.2026.114837}.

\bibitem[Daou and Matalon(2001)]{DaouMatalon2001}
J.~Daou and M.~Matalon.
\newblock Flame propagation in {P}oiseuille flow under adiabatic conditions.
\newblock \emph{Combustion and Flame}, 124:\penalty0 337--349, 2001.
\newblock \doi{10.1016/S0010-2180(00)00209-1}.

\bibitem[Daou and Matalon(2002)]{DaouMatalon2002}
J.~Daou and M.~Matalon.
\newblock Influence of conductive heat-losses on the propagation of premixed
  flames in channels.
\newblock \emph{Combustion and Flame}, 128:\penalty0 321--339, 2002.
\newblock \doi{10.1016/S0010-2180(01)00362-5}.

\bibitem[Kurdyumov and
  Fern\'andez-Tarrazo(2002)]{KurdyumovFernandezTarrazo2002}
V.~N. Kurdyumov and E.~Fern\'andez-Tarrazo.
\newblock Lewis number effect on the propagation of premixed laminar flames in
  narrow open ducts.
\newblock \emph{Combustion and Flame}, 128:\penalty0 382--394, 2002.
\newblock \doi{10.1016/S0010-2180(01)00358-3}.

\bibitem[Kurdyumov(2011)]{Kurdyumov2011}
V.~N. Kurdyumov.
\newblock Lewis number effect on the propagation of premixed flames in narrow
  adiabatic channels: Symmetric and non-symmetric flames and their linear
  stability analysis.
\newblock \emph{Combustion and Flame}, 158\penalty0 (7):\penalty0 1307--1317,
  2011.
\newblock \doi{10.1016/j.combustflame.2010.11.011}.

\bibitem[Short and Kessler(2009)]{ShortKessler2009}
M.~Short and D.~A. Kessler.
\newblock Asymptotic and numerical study of variable-density premixed flame
  propagation in a narrow channel.
\newblock \emph{Journal of Fluid Mechanics}, 638:\penalty0 305--337, 2009.
\newblock \doi{10.1017/S0022112009990966}.

\bibitem[Dejoan et~al.(2019)Dejoan, Jim\'enez, and Kurdyumov]{Dejoan2019}
A.~Dejoan, C.~Jim\'enez, and V.~N. Kurdyumov.
\newblock Critical conditions for non-symmetric flame propagation in narrow
  channels: Influence of the flow rate, the thermal expansion, the {L}ewis
  number and heat-losses.
\newblock \emph{Combustion and Flame}, 209:\penalty0 430--440, 2019.
\newblock \doi{10.1016/j.combustflame.2019.08.011}.

\bibitem[Ju and Xu(2005)]{JuXu2005}
Y.~Ju and B.~Xu.
\newblock Theoretical and experimental studies on mesoscale flame propagation
  and extinction.
\newblock \emph{Proceedings of the Combustion Institute}, 30:\penalty0
  2445--2453, 2005.
\newblock \doi{10.1016/j.proci.2004.08.234}.

\bibitem[Pearce and Daou(2014)]{PearceDaou2014}
P.~Pearce and J.~Daou.
\newblock Taylor dispersion and thermal expansion effects on flame propagation
  in a narrow channel.
\newblock \emph{Journal of Fluid Mechanics}, 754:\penalty0 161--183, 2014.
\newblock \doi{10.1017/jfm.2014.404}.

\bibitem[Daou et~al.(2018)Daou, Pearce, and Al-Malki]{DaouPearceAlMalki2018}
J.~Daou, P.~Pearce, and F.~Al-Malki.
\newblock {T}aylor dispersion in premixed combustion: Questions from turbulent
  combustion answered for laminar flames.
\newblock \emph{Physical Review Fluids}, 3:\penalty0 023201, 2018.
\newblock \doi{10.1103/PhysRevFluids.3.023201}.

\bibitem[Taylor(1953)]{Taylor1953}
G.~I. Taylor.
\newblock Dispersion of soluble matter in solvent flowing slowly through a
  tube.
\newblock \emph{Proceedings of the Royal Society of London A}, 219:\penalty0
  186--203, 1953.
\newblock \doi{10.1098/rspa.1953.0139}.

\bibitem[Daou et~al.(2023)Daou, Kelly, and Landel]{DaouKellyLandel2023}
J.~Daou, A.~Kelly, and J.~Landel.
\newblock Flame stability under flow-induced anisotropic diffusion and heat
  loss.
\newblock \emph{Combustion and Flame}, 248:\penalty0 112588, 2023.
\newblock \doi{10.1016/j.combustflame.2022.112588}.

\bibitem[Rajamanickam and Daou(2023)]{RajamanickamDaou2023}
P.~Rajamanickam and J.~Daou.
\newblock A thick reaction zone model for premixed flames in two-dimensional
  channels.
\newblock \emph{Combustion Theory and Modelling}, 27\penalty0 (4):\penalty0
  487--507, 2023.
\newblock \doi{10.1080/13647830.2023.2174046}.

\bibitem[Veeraragavan and Cadou(2011)]{Veeraragavan2011}
A.~Veeraragavan and C.~P. Cadou.
\newblock Flame speed predictions in planar micro/mesoscale combustors with
  conjugate heat transfer.
\newblock \emph{Combustion and Flame}, 158\penalty0 (11):\penalty0 2178--2187,
  2011.
\newblock \doi{10.1016/j.combustflame.2011.04.006}.

\bibitem[Deavours(1974)]{Deavours1974}
C.~A. Deavours.
\newblock An exact solution for the temperature distribution in parallel plate
  {P}oiseuille flow.
\newblock \emph{Journal of Heat Transfer}, 96:\penalty0 489--495, 1974.
\newblock \doi{10.1115/1.3450234}.

\bibitem[Papoutsakis et~al.(1980)Papoutsakis, Ramkrishna, and
  Lim]{Papoutsakis1980}
E.~Papoutsakis, D.~Ramkrishna, and H.~C. Lim.
\newblock The extended {G}raetz problem with {D}irichlet wall boundary
  conditions.
\newblock \emph{Applied Scientific Research}, 36:\penalty0 13--34, 1980.
\newblock \doi{10.1007/BF00420067}.

\bibitem[Cotta(1990)]{Cotta1990}
R.~M. Cotta.
\newblock Hybrid numerical/analytical approach to nonlinear diffusion problems.
\newblock \emph{Numerical Heat Transfer, Part B: Fundamentals}, 17:\penalty0
  217--226, 1990.
\newblock \doi{10.1080/10407799008961740}.

\bibitem[Cotta and Mikhailov(1997)]{CottaMikhailov1997}
R.~M. Cotta and M.~D. Mikhailov.
\newblock \emph{Heat Conduction: Lumped Analysis, Integral Transforms, Symbolic
  Computation}.
\newblock Wiley, Chichester, 1997.
\newblock ISBN 0471956481.

\bibitem[Aparecido et~al.(1989)Aparecido, Cotta, and
  \"Ozi\c{s}ik]{Aparecido1989}
J.~B. Aparecido, R.~M. Cotta, and M.~N. \"Ozi\c{s}ik.
\newblock Analytical solutions to two-dimensional diffusion type problems in
  irregular geometries.
\newblock \emph{Journal of the Franklin Institute}, 326:\penalty0 421--434,
  1989.
\newblock \doi{10.1016/0016-0032(89)90021-5}.

\bibitem[Landau(1950)]{Landau1950}
H.~G. Landau.
\newblock Heat conduction in a melting solid.
\newblock \emph{Quarterly of Applied Mathematics}, 8:\penalty0 81--94, 1950.
\newblock \doi{10.1090/qam/33441}.

\bibitem[Mikhailov and \"Ozi\c{s}ik(1984)]{MikhailovOzisik1984}
M.~D. Mikhailov and M.~N. \"Ozi\c{s}ik.
\newblock \emph{Unified Analysis and Solutions of Heat and Mass Diffusion}.
\newblock Wiley, New York, 1984.

\bibitem[Cotta(1993)]{Cotta1993}
R.~M. Cotta.
\newblock \emph{Integral Transforms in Computational Heat and Fluid Flow}.
\newblock CRC Press, Boca Raton, 1993.

\bibitem[Kurdyumov and Jim\'enez(2014)]{Kurdyumov2014}
V.~N. Kurdyumov and C.~Jim\'enez.
\newblock Propagation of symmetric and non-symmetric premixed flames in narrow
  channels: Influence of conductive heat-losses.
\newblock \emph{Combustion and Flame}, 161:\penalty0 927--936, 2014.
\newblock \doi{10.1016/j.combustflame.2013.10.002}.

\bibitem[Matkowsky and Sivashinsky(1979)]{MatkowskySivashinsky1979}
B.~J. Matkowsky and G.~I. Sivashinsky.
\newblock An asymptotic derivation of two models in flame theory associated
  with the constant density approximation.
\newblock \emph{SIAM Journal on Applied Mathematics}, 37:\penalty0 686--699,
  1979.
\newblock \doi{10.1137/0137051}.

\bibitem[Williams(1985)]{Williams1985}
F.~A. Williams.
\newblock \emph{Combustion Theory}.
\newblock Benjamin/Cummings, Menlo Park, 2nd edition, 1985.

\bibitem[Buckmaster and Ludford(1982)]{BuckmasterLudford1982}
J.~D. Buckmaster and G.~S.~S. Ludford.
\newblock \emph{Theory of Laminar Flames}.
\newblock Cambridge University Press, Cambridge, 1982.
\newblock \doi{10.1017/CBO9780511569531}.

\bibitem[Buckmaster(1993)]{Buckmaster1993}
J.~Buckmaster.
\newblock The structure and stability of laminar flames.
\newblock \emph{Annual Review of Fluid Mechanics}, 25:\penalty0 21--53, 1993.
\newblock \doi{10.1146/annurev.fl.25.010193.000321}.

\bibitem[Law(2006)]{Law2006}
C.~K. Law.
\newblock \emph{Combustion Physics}.
\newblock Cambridge University Press, Cambridge, 2006.
\newblock \doi{10.1017/CBO9780511754517}.

\bibitem[Dold et~al.(2003)Dold, Thatcher, and Shah]{Dold2003}
J.~W. Dold, R.~W. Thatcher, and A.~A. Shah.
\newblock High order effects in one step reaction sheet jump conditions for
  premixed flames.
\newblock \emph{Combustion Theory and Modelling}, 7\penalty0 (1):\penalty0
  109--127, 2003.
\newblock \doi{10.1088/1364-7830/7/1/306}.

\bibitem[Kurdyumov(2019)]{Kurdyumov2019}
V.~N. Kurdyumov.
\newblock Propagation of premixed isobaric flames in narrow channels with
  heat-losses: The asymptotic analysis revised and reliance on the flame-sheet
  model.
\newblock \emph{Combustion and Flame}, 206:\penalty0 138--149, 2019.
\newblock \doi{10.1016/j.combustflame.2019.04.048}.

\bibitem[Zel'dovich et~al.(1985)Zel'dovich, Barenblatt, Librovich, and
  Makhviladze]{Zeldovich1985}
Ya.~B. Zel'dovich, G.~I. Barenblatt, V.~B. Librovich, and G.~M. Makhviladze.
\newblock \emph{The Mathematical Theory of Combustion and Explosions}.
\newblock Consultants Bureau, New York, 1985.
\newblock \doi{10.1007/978-1-4613-2349-5}.

\bibitem[Schoegl et~al.(2019)Schoegl, Sauer, and Sharma]{Schoegl2019}
I.~Schoegl, V.~M. Sauer, and P.~Sharma.
\newblock Predicting combustion characteristics in externally heated
  micro-tubes.
\newblock \emph{Combustion and Flame}, 204:\penalty0 33--48, 2019.
\newblock \doi{10.1016/j.combustflame.2019.02.029}.

\bibitem[Matalon and Matkowsky(1982)]{MatalonMatkowsky1982}
M.~Matalon and B.~J. Matkowsky.
\newblock Flames as gasdynamic discontinuities.
\newblock \emph{Journal of Fluid Mechanics}, 124:\penalty0 239--259, 1982.
\newblock \doi{10.1017/S0022112082002481}.

\bibitem[Clavin(1985)]{Clavin1985}
P.~Clavin.
\newblock Dynamic behavior of premixed flame fronts in laminar and turbulent
  flows.
\newblock \emph{Progress in Energy and Combustion Science}, 11:\penalty0 1--59,
  1985.
\newblock \doi{10.1016/0360-1285(85)90012-7}.

\bibitem[Matalon et~al.(2003)Matalon, Cui, and Bechtold]{Matalon2003}
M.~Matalon, C.~Cui, and J.~K. Bechtold.
\newblock Hydrodynamic theory of premixed flames: Effects of stoichiometry,
  variable transport coefficients and arbitrary reaction orders.
\newblock \emph{Journal of Fluid Mechanics}, 487:\penalty0 179--210, 2003.
\newblock \doi{10.1017/S0022112003004683}.

\bibitem[\"Ozi\c{s}ik(1993)]{Ozisik1993}
M.~N. \"Ozi\c{s}ik.
\newblock \emph{Heat Conduction}.
\newblock Wiley, New York, 2nd edition, 1993.

\bibitem[Cotta and Mikhailov(1993)]{CottaMikhailov1993}
R.~M. Cotta and M.~D. Mikhailov.
\newblock Integral transform method.
\newblock \emph{Applied Mathematical Modelling}, 17:\penalty0 156--161, 1993.
\newblock \doi{10.1016/0307-904X(93)90041-E}.

\bibitem[Kierzenka and Shampine(2001)]{Kierzenka2001}
J.~Kierzenka and L.~F. Shampine.
\newblock A {BVP} solver based on residual control and the {MATLAB PSE}.
\newblock \emph{ACM Transactions on Mathematical Software}, 27:\penalty0
  299--316, 2001.
\newblock \doi{10.1145/502800.502801}.

\end{thebibliography}

\end{document}